\pdfoutput=1

\documentclass[journal]{IEEEtran}
\usepackage[justification=raggedright,singlelinecheck=false]{caption}
\ifCLASSINFOpdf
  \usepackage[pdftex]{graphicx}
\else
\fi
\usepackage{amsmath}
\usepackage{amsfonts}
\usepackage{hyperref}
\usepackage{array}
\usepackage{siunitx}
\usepackage{multirow}
\usepackage{needspace}
\usepackage{booktabs}

\usepackage{amssymb}

\begin{document}
%
\title{Real-time Hemodynamic Forecasting and Clinical Risk Assessment via Hybrid Mechanistic Modeling: A Medical Digital Twin Approach for Improved Septic Shock Management}
%
%
%

\author{Tien~Comlekoglu,
        Emily~Rabinovich,
        Carlos~Vega,
        Hristina~Kostadinova,
        Luis~Sordo~Vieira,
        Reinhard~Laubenbacher,
        Adam~Austin,
        Borna~Mehrad,
        and~T.J.~Sego
\thanks{T. Comlekoglu is with the Department of Medicine at the University of Florida, Gainesville, FL, 32611 USA, and the UVA Comprehensive Cancer Center, University of Virginia Health System, Charlottesville, VA, 22908 USA.}
\thanks{E. Rabinovich is with the Department of Surgery, University of Virginia Health System, Charlottesville, VA, 22908 USA.}
\thanks{C. Vega is with Kaufman Hall, Chicago, IL, 60606 USA.}
\thanks{H. Kostadinova is with the College of Liberal Arts and Sciences, University of Florida, Gainesville, FL, 32611 USA.}
\thanks{L. Sordo Vieira, R. Laubenbacher, A. Austin, B. Mehrad, and T.J. Sego are with the Department of Medicine at the University of Florida, Gainesville, FL, 32611  USA.}
\thanks{Manuscript received January 22, 2026.}
\thanks{This work has been submitted to the IEEE for possible publication. Copyright may be transferred without notice, after which this version may no longer be accessible.}}

\maketitle

\begin{abstract}

Septic shock is the most dangerous systemic manifestation of infection resulting in compromised end-organ perfusion. Current management is largely reactive, since it is currently difficult to predict decline in blood pressure in the intensive care setting. In this work, we introduce a framework for iterative Bayesian inference upon a mechanistic model of the cardiovascular system for forecasting tachycardia and hypotension in septic shock patients. We apply our framework to forecast heart rate and blood pressure from patients identified to have been diagnosed with septic shock in retrospect. We generated a computational “digital twin” personalized to each subject’s real-time heart rate and blood pressure data via a combined mechanistic modeling and Bayesian inference approach. Our digital twin is a dynamic virtual model of an individual’s relevant physiology that allows for continuous forecasting of heart-rate and blood pressure. This digital twin framework achieves greater than 80\% area under the receiver operator characteristic curve at forecasting hypotension and tachycardia. In a comparison with an existing clinical forecasting technology, our approach delivers comparative accuracy to predict hypotension over the same forecasting periods and similar performance capability but over greater forecasting periods. Our approach represents a step towards personalized, anticipatory therapy for the clinical management of septic shock. 

\end{abstract}

\begin{IEEEkeywords}
Digital twin, septic shock, critical care, Bayesian learning, mechanistic modeling
\end{IEEEkeywords}

%
\IEEEpeerreviewmaketitle

\section{Introduction}
\IEEEPARstart{S}{epsis} is one of the most poorly understood and costly causes of death worldwide. Septic shock, a severe form of sepsis characterized by significant circulatory derangements, is regularly treated in intensive care units (ICUs) with little time to interrogate patient pathophysiology for personalizing therapy. For example, during septic shock management, resuscitative efforts to maintain blood pressure support and end-organ perfusion include the administration of fluid and/or pressor medications, with significant risk of incorrect patient assessment and under- or over-treatment \cite{Weigl_2022,Carlos_Sanchez_2023,Shi_2020}. 

The development of medical digital twins is an emerging focus of computational research for numerous biomedical applications. A medical digital twin is a virtual representation that is coupled with the physical system it represents via two-way data exchange. Data is regularly collected from the physical system to update the virtual representation, which in turn produces updated information about the physical system, such as forecasted physical system dynamics. The virtual representation of medical digital twins has been proposed to be a system of computational models that represents a specific subject’s state of health or disease and continually incorporates new health data in order to inform with updated recommendations and interventions for personalized medical care \cite{Bjornsson_2019,Laubenbacher_2024,National_Academies_2024}. Successful applications of medical digital twins have resulted in model-driven medical technologies that deliver closed loop control of blood glucose for patients with type 1 diabetes \cite{Kovatchev_2019,Brown_2019}, as well as optimization of cardiac surgery for patients with congenital heart defects \cite{Shang_2019} among others. Medical digital twins have broad potential applications for many medical conditions. A consensus has recently emerged that MDTs can deliver informative patient forecasting and personalization of therapies in applications like septic shock management \cite{Bjornsson_2019}.

While general approaches have been proposed for developing medical digital twins \cite{Masison_2021,Sego_2020}, approaches to medical digital twin development remain mostly unexplored. Described within many of these proposed frameworks is the vision of a multiscale computational model with stochastic mathematical components to capture subject disease variability across a population \cite{Bottcher_2024}. Multiscale approaches require substantial computational resources and are costly, which may preclude real-time deployment in time-critical clinical scenarios such as in sepsis management, where the rapid integration of hemodynamic and organ dysfunction data into medical digital twin technologies may directly influence survival. 

\begin{figure}[!htb]
    \centering
    \includegraphics[width=\columnwidth]{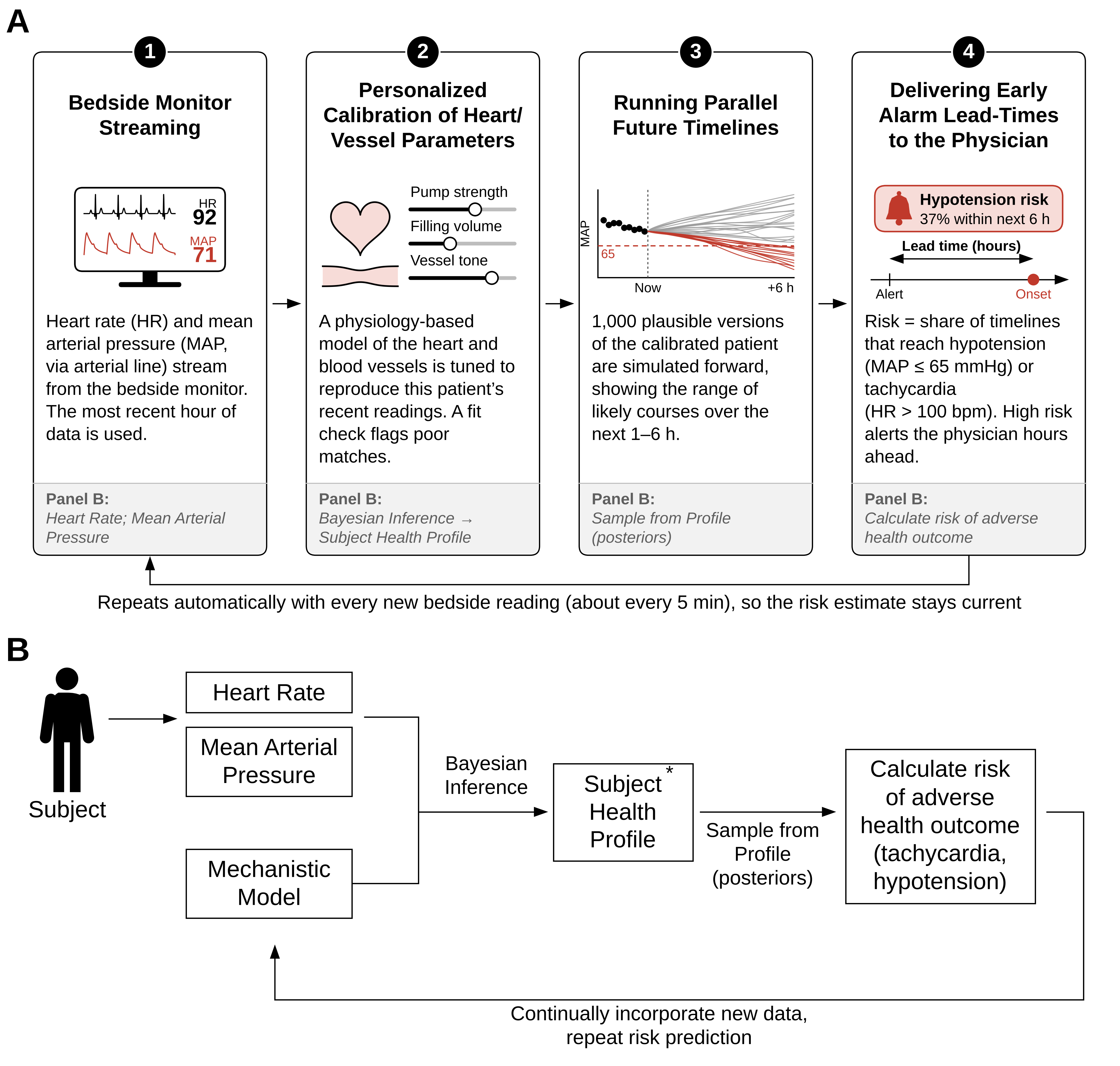}
    \caption{Hybrid approach to continuous forecasting and adverse event risk prediction. (A) explains the proposed clinical workflow with process map described in (B). An iterative Bayesian inference approach is used to define posterior distributions of mechanistic model parameters that best describe the subject's health data. Posteriors are evaluated for convergence (* indicates satisfaction of sampling diagnostic criteria) and altogether define a "Profile" that describes the subject's current health state. Monte Carlo sampling from this profile allows for risk prediction of future adverse health outcomes such as hypotension or tachycardia. Finally, real-time data is continually incorporated for updated forecasting and risk prediction in a continuous, closed-loop manner.}
    \label{fig:Fig1}
\end{figure}

To realize the vision of the medical digital twin, we sought to define a general hybrid (mathematical and statistical) framework for adapting mechanistic mathematical models as the virtual representation of a medical digital twin. Ordinary differential equation (ODE) and lumped-parameter models are computationally efficient and commonly used mathematical methods to encode mechanistic understanding of physiologic processes for use in subject-specific simulation \cite{Garber_2022}. Thus, they are promising candidates for time-sensitive applications. In our proposed medical digital twin framework, we leverage these deterministic models to condition a statistical model on incoming patient data using Bayesian inference, which we use to generate personalized patient forecasting. In this work, we demonstrate the utility of this framework in a simulated clinical application using real-world clinical data from the eICU dataset \cite{Pollard_2018}. Specifically, we demonstrate that our framework can deliver continuously updated, personalized forecasting, including accuracy reporting, uncertainty quantification, and application-specific clinical risk assessment, using sparse, noisy clinical data.

\section{Methods}

\subsection{Overview}

We developed an automated, mechanistic machine learning approach to generate real-time forecasting of patient health dynamics using an iterative Bayesian inference technique and a mechanistic mathematical model (Figure \ref{fig:Fig1}). This approach iteratively generates probability distributions for mechanistic model parameters and initial conditions using Maximum Likelihood Estimation while training to timeseries data of recent patient vitals history. After training, the accuracy of generated distributions is quantified via a statistical test for reporting how well distributions describe training data in real time. Our approach then generates a forecast of future health states by simulating a sample of these probability distributions, producing a probability distribution of health states at future times. We assess the performance of generated future health state distributions to accurately forecast later recorded patient vitals through retrospective analysis. Finally, our approach produces predicted probabilities of future adverse health states such as tachycardia and hypotension. These procedures occur in response to new measured vitals, producing frequently updated forecasts and clinical risk assessments.

\subsection{Hybrid Formalism}

Our approach combines mathematical and statistical models of patient vitals to generate probability distributions of future patient vitals and predicted likelihood of future adverse health states. We consider a mathematical model describing the dynamics of patient vitals and other related variables $z_i$ with the general dynamical form,

\begin{equation}
\dot{z}_i = m_i \left(z_j, p_k, t \right), \quad z_i \in Z \subset \mathbb{R}^n .
\end{equation}
\\
Here $m_i$ are a set of rate equations, $p_i$ are a set of model parameters, $t$ is time, and $Z$ is the space of possible health states according to the mathematical model. The mathematical model is subject to the initial conditions $z_i (t_0)$ at initial time $t=t_0$. In our application, $t_0$ is the beginning of the current patient vitals history used for training. We consider a concomitant statistical model describing timeseries data of recent patient vitals history measured over $t \in [t_0,t_1 ]$ in vectorized form $y_i$ with the general regression model, 

\begin{equation}
y_i = f_i \left(\theta_j, k \right) + \epsilon_i .
\end{equation}
\\
Here $f_i$ is a regression function that maps mathematical model outputs to patient vitals history by observable and time, $\theta_i \in \Theta \subset \mathbb{R}^m$ are mathematical model parameters and initial conditions from parameter space $\theta$ that we seek to infer, $x_i$ are mathematical model state variables and initial conditions are assumed to be constant, and $\epsilon_i$ are errors we minimize during inference. 

We generate a distributional form of $\theta_i$ (a sampling of mathematical model parameter initial conditions) via Bayesian inference. We defined a prior distribution $\theta_i \sim p(\theta_i \mid \alpha_j )$ with hyperparameters $\alpha_i$ and seek to determine a posterior distribution $\theta_i \sim p(\theta_i \mid y_j)$ conditioned on recent patient vitals history $y_i$ from which we may use for future forecasting. We refer to the posterior distribution $p(\theta_i \mid y_j)$ of the mathematical model parameters and initial conditions as a "profile" because the posterior distribution describes the likelihood of their values and correlations between them, which are physiologically interpretable by a domain expert or clinician via the mathematical model, as the mathematical model was developed to describe known physiological mechanisms. We compute a profile via Maximum Likelihood Estimation by maximizing the likelihood of the recent patient vitals history $y_i \sim p(y_i \mid \theta_j)$ using Bayes' Theorem, 

\begin{equation}
p\left(\theta_i \mid y_j \right) \propto p\left(y_i \mid \theta_j \right) p\left(\theta_j \mid \alpha_k \right).
\end{equation}
\\
We perform Maximum Likelihood Estimation by maximizing the log-likelihood function $\log(L) = - \epsilon_i \epsilon_i$ of the regression model error $\epsilon_i$. We generate a forecast by sampling from the posterior. In general terms, we define a forecast for stochastic process $x$ as $x \sim p(x \mid y_j)$, where 

\begin{equation}
p \left(x \mid y_i \right) = \int_\Theta p\left(x \mid \theta_j \right) p\left(\theta_j \mid y_i \right) d\theta_j .
\end{equation}
\\
In practice, we compute a forecast for state variables via mathematical model simulation while sampling a profile. Hence, we describe the mathematical model variables $z_i (t)$ as stochastic processes with distribution $p(z_i (t) | y_i)$. 

\subsection{Application Outputs}

For assessing accuracy of conditioning on patient vitals history $y_i$, we compute the fraction of training data within the $(1-\alpha)$ interval with the function $\rho$, 

\begin{equation}
\rho(\theta_i, y_j) = \frac{\sum_{y \in y_j} \mathbf{1}_{Q_\alpha}(y)}{\sum_{y \in y_j} 1}, \quad Q_\alpha = \left[ q_{\frac{\alpha}{2}}, q_{1 - \frac{\alpha}{2}} \right].
\end{equation}

Here $q_n$ is the $n$th quantile. The function $\rho$ is analogous to testing whether one rejects a hypothesis with significance level $\alpha$ that a measurement $y$ is a realization of a distribution generated from posterior predictive sampling. A $\rho$ value near one indicates that the current representation of the patient cannot be rejected as invalid, whereas decreasing $\rho$ to zero increasingly indicates deficiencies in the current representation of the patient. In practice, we compute the indicator function $\mathbf{1}_{(Q_\alpha)} (y)$ by testing whether a value $y$ is in the computed quantile range $Q_\alpha$ for trajectories from mathematical model simulation while sampling the posterior distribution.

For retrospectively assessing the accuracy of posteriors to predict future data $y_i'$ (i.e., patient measurements at later times $t>t_1$), we compute the fraction of future data within the $(1-\alpha)$ interval with the function $\rho'$, 

\begin{equation}
\rho'(\theta_i, y_j, y'_k) = \frac{\sum_{y \in y'_k} \mathbf{1}_{Q_\alpha}(y)}{\sum_{y \in y'_k} 1}.
\end{equation}

Similarly to $\rho$, a $\rho'$ value equal to one indicates that all retrospectively tested future measurements were within the quantile range $Q_\alpha$ and cannot be rejected as inaccurately forecasted with significance level $\alpha$. Hence $\rho'$ is a benchmark diagnostic that measures the accuracy of predicted future health states. In practice, we compute $\rho'$ for increasing period of forecasted time within clinically meaningful periods and evaluate how far into the future patient health states were accurately forecasted. 

For predicting the likelihood of an adverse health state, we define an adverse health state as a state variable $z=z(t) \in Z_i$ being in a region $R_z \subset Z$ of the state space $Z$ (e.g., MAP 65 mmHg or less for hypotension). We compute the risk $r_z$ of an adverse health state as the probability of $z$ being in $R_z$ over a period $t \in [t_1,t_2 ],$ 

\begin{equation}
r_Z(t) = p(t \in [t_1, t_2], z(t) \in R_Z).
\end{equation}

\begin{figure}[!htb]
    \centering
    \includegraphics[width=\columnwidth]{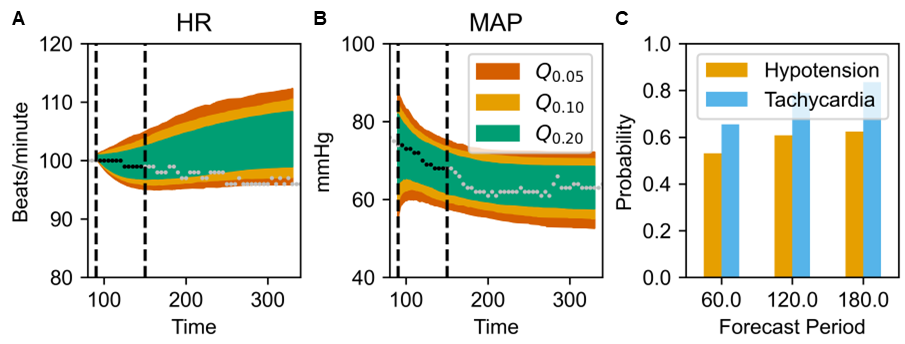}
    \caption{Demonstrative outputs in response to new patient data. \textbf{(A, B),} A time window of recent patient vitals history is used as training data for generating a forecast of future health states and likelihood of adverse health states. Forecasts are a probability distribution of health states at future times. The time window is shown in both panels as dashed vertical lines. Patient data in and after the time window are shown as dots. \textbf{(C),} Likelihood of adverse health states is produced as the probability of future patient health states deviating from acceptable ranges over a given future period, here shown for tachycardia and hypotension. Likelihoods correspond to forecasts shown in panels A and B.}
    \label{fig:Fig2}
\end{figure}

We compute $r_z$ for periods of future time starting from the end of a time window using Monte Carlo sampling of the posterior distribution of an update (here using a sample size of 1,000) and counting the fraction of trajectories that enter $R_z$ over the period (Figure \ref{fig:Fig2}). 

\subsection{Automated Profile Generation}

Bayesian workflows typically generate a posterior distribution through an iterative process of refining the configuration of a sampler until a generated posterior is assessed as satisfactory by various criteria \cite{Gelman_2014}. Since our target application is real-time patient monitoring and forecasting, our procedure for generating a new profile in response to new patient data must be automated, requiring no human intervention to operate in deployment. Hence, our approach employs criteria for iteratively generating a profile that achieves certain quality metrics through successive stages of sampling, evaluation, and refinement. 

To generate a profile, we use the No-U-turn sampler, an automated sampling algorithm based on the Hamiltonian Monte Carlo method \cite{Homan_2014}. We use the split-$\hat{R}$ diagnostic to measure the convergence of sampling and effective sample size (ESS) to measure the information contained within a sample \cite{Vehtari_2020}. Generally, split-$\hat{R}$ goes to one and ESS increases with increasing sample size. We set a maximum split-$\hat{R}$ and minimum ESS as sampling criteria for whether a generated posterior is accepted.

Our sampling procedure for generating updated posteriors is: 1. run several sampler tuning iterations; 2. generate a profile; and 3. test whether both sampler criteria are satisfied. In the cases where either sampling criterion is not satisfied, we use the generated posterior as the new prior and repeat the sampling procedure. We perform this procedure to ensure convergence in application, and to induce a sufficiently concentrated posterior distribution as to be rendered useful. We do not continue to repeat the sampling procedure beyond merely satisfying the sampler criteria as we intend to avoid overfitting or over-concentrating the posterior distribution which we would expect would result in a poor prediction model. In general, we construct a prior from sample data as a Gaussian copula using Gaussian kernel density estimation and inverse transform sampling. When constructing a prior, we initially assume uniform sample data over specified bounds. When iterating in our sampling procedure, we use sample data from the posterior of the most recent iteration to construct the prior for the next iteration. The sampling parameters used in this study are provided in Supplementary Table S2. The distribution of update times as well as number of update attempts are included in Figure S3 and Figure S4 respectively.

\subsection{Mathematical Model of Patient Hemodynamics}

In this work, we employed a hemodynamic systems model as the mathematical model of our approach \cite{Fu_2022}. The model uses ODEs to describe the dynamics of hemodynamic variables relevant to forecasting patient vitals, including heart rate $H$, mean arterial pressure $M$, cardiac contractility $C$, end diastolic volume $D$, and total peripheral resistance $R$. We use the form, 

\begin{align}
\frac{dC}{dt} &= k \left( B_C \frac{1 - \eta M}{1 - \eta B_M} - C \right), \\
\frac{dD}{dt} &= k (B_D - D), \\
\frac{dH}{dt} &= k \left( B_H \frac{1 - \eta M}{1 - \eta B_M} - H \right), \\
\frac{dR}{dt} &= k \left( B_R \frac{1 - \eta M}{1 - \eta B_M} - R \right), \\
M &= (D - V_o) \frac{HRC}{HR + C}.
\end{align}

where $k$ is a rate parameter, $\eta$ is a feedback effect parameter, $V_o$ is left ventricle zero pressure volume, and $B_H$, $B_M$, $B_C$, $B_D$, and $B_R$ are baseline parameters for $H$, $M$, $C$, $D$, and $R$, respectively. 

In this work, we treat the mathematical model parameters $k$ and $\eta$ as constant parameters and the baseline parameters, rate parameter $k$, zero pressure volume $V_o$, and initial conditions $H(t_0 )$, $M(t_0 )$, $C(t_0 )$, $D(t_0 )$, and $R(t_0 )$ as statistical model parameters to determine via inference. Constant parameter values were taken from \cite{Fu_2022} and bounds for inferred parameter distributions were taken or derived from the physiological literature (Table~\ref{tab:table1_hybridparams}). 

\begin{table}[!htb]
\centering
\caption{Parameter values and ranges used in the hybrid approach. Adjustments to bounds were made to prevent producing truncated posterior distributions at parameter bounds.}
\label{tab:table1_hybridparams}
\footnotesize
\setlength{\tabcolsep}{2pt}
\renewcommand{\arraystretch}{1.0}
\begin{tabular}{|>{\raggedright\arraybackslash}p{2.1cm}|>{\raggedright\arraybackslash}p{1.0cm}|>{\raggedright\arraybackslash}p{1.25cm}|>{\raggedright\arraybackslash}p{1.3cm}|>{\raggedright\arraybackslash}p{2.35cm}|}
\hline
\textbf{Name} & \textbf{Symbol} & \multicolumn{2}{c|}{\textbf{Value}} & \textbf{Justification} \\ \hline
Rate parameter ($min.^{-1}$) & $k$ & \multicolumn{2}{l|}{0.01383} & \cite{Fu_2022} \\ \hline
Feedback effect parameter ($mmHg^{-1}$) & $\eta$ & \multicolumn{2}{l|}{0.005580} & \cite{Fu_2022} \\ \hline
\textbf{Name} & \textbf{Symbol} & \textbf{Minimum} & \textbf{Maximum} & \textbf{Justification} \\ \hline
Baseline and initial heart rate (BPM) & $B_H,\allowbreak H(t_0)$ & 0.000 & 150.0 & Application relevance \\ \hline
Baseline mean arterial pressure (mmHg) & $B_M$ & 0.000 & 120.0 & Application relevance \\ \hline
Baseline and initial contractility ($mmHg \cdot ml^{-1}$) & $B_C,\allowbreak C(t_0)$ & 0.000 & 118.4 & Derived from other bounds using hemodynamics model relationships \\ \hline
Baseline and initial end diastolic volume (ml) & $B_D,\allowbreak D(t_0)$ & 10.00 & 219.0 & Adjusted downward from \cite{Cain_2009} \\ \hline
Baseline and initial total peripheral resistance ($mmHg \cdot min \cdot ml^{-1}$) & $B_R,\allowbreak R(t_0)$ & 0.000 & 0.131 & Adjusted upward from physiological limits for mean arterial pressure of 180 mmHg and cardiac output of 5,500 mL/min \cite{Klingensmith_2016} \\ \hline
Zero pressure volume (ml) & $V_o$ & 10.00 & 80.00 & \cite{Inuzuka_2018} \\ \hline
\end{tabular}
\end{table}

We considered two adverse health states relevant to blood pressure support in sepsis patient monitoring and forecasting. First, we consider a risk of tachycardia $r_H$, defined by a heart rate greater than 100 BPM $R_H = \{ H : H > 100 \}$. Second, we considered a risk of hypotension $r_M$, defined by a mean arterial pressure of 65 mmHg or below $R_M = \{ M : M \leq 65 \}$. 

\subsection{Clinical Data}

We used the eICU Collaborative Research Database, a multi‑center, de‑identified ICU database containing high‑granularity clinical data (vital signs, medications/infusions, diagnoses, etc.) for $>$200,000 ICU stays, to construct clinical groups for retrospective analysis \cite{Pollard_2018}. We identified septic shock cases via ICD codes recorded in the eICU diagnosis table. Cases were identified by containing either of ICD codes ICD‑9: 785.52 (septic shock) or ICD‑10: R65.21 (severe sepsis with septic shock). All cases inclusive of shock and therefore included in our analyses were identified solely through ICD coding. We selected cases with recorded measurements of heart rate via heart rate monitor and mean arterial pressure via arterial line. We selected patient cases by data availability and extracted excerpts of 8 to 12 hours of time series data where no greater than five minutes elapsed between records of either vital sign. Excerpts where a patient may already be hypotensive and/or tachycardic are included in our dataset and the adverse-event analyses. To test sensitivity of performance to vasopressor exposure, we stratified cases by infusion of any of the vasopressor agents: norepinephrine, phenylephrine, vasopressin, epinephrine, or dopamine, at any time during ICU stay. We labeled the group having received a vasopressor as “required vasopressor”, and the group having not received a vasopressor “no vasopressor”. This retrospective analysis considered 500 excerpts per group (Table \ref{tab:table2_clinical_groups}). This number was selected as it was sufficient for our study while allowing us to proceed given the computational resources available to us. Excerpts from patients who may have died during their recorded clinical course in the eICU dataset were not isolated or removed from analysis. Additional cohort selection flow visualization is included in Supplementary Figure S1.

\subsection{Exclusion Criteria}

To minimize heterogeneity in hemodynamic phenotypes and ensure that study patients most accurately reflected sepsis-related pathophysiology rather than alternative mechanisms of shock, a priori exclusion criteria using ICD-9 and ICD-10 diagnostic codes were applied. Patients were excluded if their primary admission diagnosis or secondary diagnoses suggested conditions with the potential to independently drive shock physiology distinct from sepsis in alignment with the Third International Consensus Definitions for Sepsis and Septic Shock (Sepsis-3) recommendations to ensure consistency with widely accepted sepsis cohort definitions \cite{Singer_2016,Shankar_2016}. Specifically, individuals with cardiogenic causes (e.g. acute myocardial infarction or congestive heart failure); hemorrhagic causes (e.g. gastrointestinal bleeding); trauma-related causes (e.g. spinal cord or traumatic brain injury); obstructive causes (e.g. pulmonary embolism or cardiac tamponade); and other non-septic shock states (e.g. anaphylaxis) were excluded (Supplementary Table S1).

\begin{table}[!htb]
\centering
\caption{Summary of the clinical groups used in this study for retrospective analysis of simulated clinical scenarios. 500 excerpts of clinical time were simulated for each of over 200 patients in each group. Each excerpt consisted of 8-12 hour periods with measurements taken at intervals of no greater than five minutes. Age ranges were adapted from the U.S. National Library of Medicine Medical Subject Headings (MeSH) terms \cite{NLM_MeSH}. Observations of hypotension and tachycardia here indicate the number of measurements that satisfied the definition of each condition. The count for each drug indicates the number of patients who received the drug during the stay and not necessarily during simulated clinical time.}
\label{tab:table2_clinical_groups}
\renewcommand{\arraystretch}{0.9}
\resizebox{\columnwidth}{!}{%
\begin{tabular}{|l|l|l|}
\hline
& \textit{No Vasopressor} & \textit{Vasopressor} \\ \hline
\# Patients & 266 & 239 \\ \hline
\# Excerpts & 500 & 500 \\ \hline
\# Male & 137 & 137 \\ \hline
\# Female & 129 & 102 \\ \hline
\# Adult (18-44) & 36 & 23 \\ \hline
\# Middle Age (45-64) & 108 & 97 \\ \hline
\# Aged (65+) & 122 & 119 \\ \hline
\# HR measurements & 77,090 & 76,842 \\ \hline
\# MAP measurements & 76,998 & 76,754 \\ \hline
\# Tachycardia observations & 23,262 (30.18\%) & 27,039 (35.19\%) \\ \hline
\# Patients with tachycardia & 246 (92.48\%) & 224 (93.72\%) \\ \hline
\# Hypotension observations & 16,072 (20.87\%) & 19,284 (25.12\%) \\ \hline
\# Patients with hypotension & 254 (95.49\%) & 237 (99.16\%) \\ \hline
\# Dopamine & 0 & 14 (5.858\%) \\ \hline
\# Epinephrine & 0 & 33 (13.81\%) \\ \hline
\# Norepinephrine & 0 & 229 (95.82\%) \\ \hline
\# Phenylephrine & 0 & 67 (28.03\%) \\ \hline
\# Vasopressin & 0 & 123 (51.46\%) \\ \hline
\end{tabular}%
}
\end{table}

\subsection{Retrospective Bedside Simulation}

We simulated bedside deployment scenarios to evaluate forecasting capabilities through retrospective performance analysis. A simulation mimics real-time clinical settings by incrementally revealing patient measurements over time and generating updated forecasts. We incrementally revealed measurements from a patient time series in chronological order. Each new data point triggered the generation of an updated patient profile. All simulations were conducted using a fixed time window of 1 hour. Each profile consisted of a sample size of 1,000 simulation replicates. To characterize shorter-term and longer-term forecasting capability, we retrospectively assessed forecasting performance over the maximum future time periods of 1, 3, 6, and 12 hours. 

\subsection{Alternative Machine Learning Approach for Comparative Analysis}

We implemented an alternative machine learning approach to compare performance using Gaussian processes (GPs). GPs are a non-parametric supervised learning method for modeling complex functions, making them well-suited for regression and classification in machine learning and statistics. GPs have several advantages, including producing probabilistic predictions and posterior distributions over functions without assuming a fixed functional form. A GPs describes the probability distribution $f(t)$ at time $t$ with mean $\mu(t)$ and covariance kernel $\kappa(t,t' )$ that defines the smoothness, periodicity, and complexity of the data, 

\begin{equation}
f(t) \sim \mathcal{GP}(\mu(t), \kappa(t, t'))
\end{equation}

We implemented GPs with a constant mean and the covariance kernel, 

\begin{equation}
\begin{split}
\kappa(t, t') &= \sigma_L^2 (t - c)(t' - c) \\
&\quad + \sigma_M^2 \left( 1 + \frac{\sqrt{3}}{T} |t - t'| \right) e^{-\frac{\sqrt{3}}{T} |t - t'|}.
\end{split}
\end{equation}

The first term is a linear kernel describing non-stationarity with variance $\sigma_L$ and offset $c$. The second term is the Matérn-3/2 kernel describing stationarity with variance $\sigma_M$ and distance $T$. When generating a profile, we generate posterior distributions for all parameters of a GP for each of heart rate and mean arterial pressure. We assume that GPs are independent. Bounds for GP parameters are shown in Table \ref{tab:table_paramtable}. 

\begin{table}[!htb]
\centering
\caption{Parameter values and ranges used in the Gaussian process approach.}
\label{tab:table_paramtable}
\footnotesize
\setlength{\tabcolsep}{3pt}
\renewcommand{\arraystretch}{0.95}
\resizebox{\columnwidth}{!}{%
\begin{tabular}{|p{2.1cm}|c|l|l|p{3cm}|}
\hline
\textbf{Parameter} & \textbf{Symbol} & \textbf{Min} & \textbf{Max} & \textbf{Justification} \\ \hline
\multicolumn{5}{|c|}{\textbf{Heart rate}} \\ \hline
Mean & $\mu$ & 10.00 BPM & 150.0 BPM & Application relevance \\ \hline
Linear variance & $\sigma_L$ & 0.000 BPM & 10.00 BPM & Expected range of trends \\ \hline
Linear offset & $c$ & -10.00 min. & 10.00 min. & Expected rate and sign of trends \\ \hline
Mat\'ern variance & $\sigma_M$ & 0.000 BPM & 10.00 BPM & Expected range of short-term variations \\ \hline
Mat\'ern distance & $T$ & 5.000 min. & 50.00 min. & Assumed short-term variations \\ \hline
\multicolumn{5}{|c|}{\textbf{Mean arterial pressure}} \\ \hline
Mean & $\mu$ & 10.00 mmHg & 120.0 mmHg & Application relevance \\ \hline
Linear variance & $\sigma_L$ & 0.000 mmHg & 10.00 mmHg & Expected range of trends \\ \hline
Linear offset & $c$ & -10.00 min. & 10.00 min. & Expected rate and sign of trends \\ \hline
Mat\'ern variance & $\sigma_M$ & 0.000 mmHg & 10.00 mmHg & Expected range of short-term variations \\ \hline
Mat\'ern distance & $T$ & 5.000 min. & 50.00 min. & Assumed short-term variations \\ \hline
\end{tabular}%
}
\end{table}

\subsection{Implementation}

The hybrid and GP approaches and bedside simulations were implemented in the Python programming language. Bayesian inference was implemented with PyMC \cite{Abril_2023} and Jax \cite{Bradbury_2018}. ODE simulations were implemented with Diffrax \cite{Kidger_2022}. GPs were implemented with TinyGP \cite{Foreman_2022}. Retrospective studies were performed on University of Florida and University of Virginia high performance computing resources. All simulations were performed on single-node, 4-core jobs on UVA Rivanna AMD EPYC 9454 compute nodes and UF HiPerGator AMD EPYC 7702 compute nodes. Runtime and update distributional information are displayed in Figures \ref{fig:S3_update_time} and \ref{fig:S4_update_attempts}.

\section{Results}

\begin{figure}[!htb]
    \centering
    \includegraphics[width=\columnwidth]{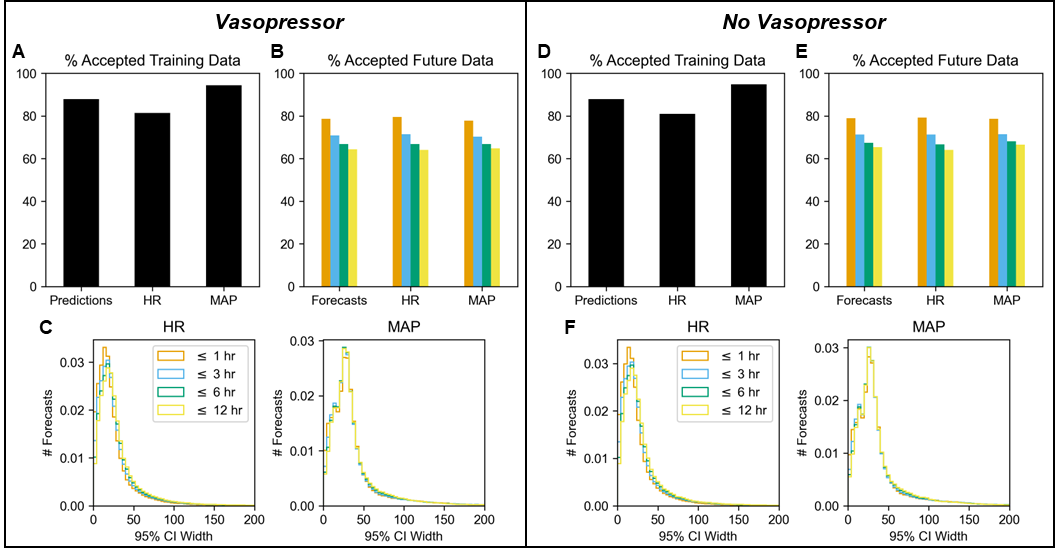}
    \caption{Group-level performance analysis of simulated clinical deployments using the hybrid approach in retrospective analysis. Deployments were simulated for 8 to 12 hours of clinical time with updated forecasts at 5-minute intervals for each of 500 excerpts in the Vasopressor (left) and No Vasopressor (right) groups. \textbf{(A)} Fraction of heart rate (“HR”), mean arterial pressure (“MAP”), and all (“Predictions”) training data within $Q_{0.05}$ for Vasopressor patients. \textbf{(B)} Fraction of heart rate, mean arterial pressure, and all (“Forecasts”) future data within $Q_{0.05}$ up to 1h (orange), 3h (blue), 6h (green), and 12h (yellow) of future time for Vasopressor patients. \textbf{(C)} Width of $Q_{0.05}$ up to 1h (orange), 3h (blue), 6h (green), and 12h (yellow) of future time for Vasopressor patients. \textbf{(D)} Fraction of heart rate, mean arterial pressure, and all training data within $Q_{0.05}$ for No Vasopressor patients. \textbf{(E)} Fraction of heart rate, mean arterial pressure, and all (“Forecasts”) future data within $Q_{0.05}$ up to 1h, 3h, 6h, and 12h of future time for No Vasopressor patients. \textbf{(F)} Width of $Q_{0.05}$ up to 1h (orange), 3h (blue), 6h (green), and 12h (yellow) of future time for No Vasopressor patients.}
    \label{fig:Fig3}
\end{figure}

In simulated bedside scenarios, 71,630 and 71,393 updates were attempted with the hybrid approach for cases from the No Vasopressor and Vasopressor groups, respectively. Of those attempted, 70,269 (98.10\%) and 69,952 (97.72\%) updates were successfully generated for cases from the No Vasopressor and Vasopressor groups, respectively. Accepting training data as those within $Q_{0.05}$ of generated distributions, 81.42\% of 908,857 heart rate measurements and 94.33\% of 908,772 mean arterial pressure measurements as training data were accepted for the No Vasopressor group (Figure \ref{fig:Fig3}A). For the No Vasopressor group, 80.92\% of 912,975 heart rate measurements and 94.80\% of 912,887 mean arterial pressure measurements as training data were accepted (Figure \ref{fig:Fig3}D). Accepting future data within $Q_{0.05}$, 79.57\% to 64.07\% of future heart rate measurements within 1 hour to 12 hours of future time, respectively, were accepted for the Vasopressor group, as was 77.84\% to 64.77\% of future mean arterial pressure measurements (Figure \ref{fig:Fig3}B). For the No Vasopressor group, 79.30\% to 64.13\% of future heart rate measurements and 78.69\% to 66.48\% of future mean arterial pressure measurements within 1 hour to 12 hours, respectively, were accepted (Figure \ref{fig:Fig3}D). To quantify uncertainty of forecasts, we measured the width of $Q_{0.05}$ over 12 hours of future time. We observed marginal differences in uncertainty between the Vasopressor and No Vasopressor groups (Figure \ref{fig:Fig3}C, F). For both groups, uncertainty in forecasts slightly increased for forecasts farther into the future, as indicated by rightward shifts in the unimodal distribution of $Q_{0.05}$ widths for heart rate and mean arterial pressure forecasts. For both groups, the majority of $Q_{0.05}$ widths for heart rate and mean arterial pressure forecasts were in [0, 50] BPM and [0, 50] mmHg, respectively, with peaks around 20 BPM for heart rate and 25 mmHg for mean arterial pressure. 

\begin{figure}[!htb]
    \centering
    \includegraphics[width=\columnwidth]{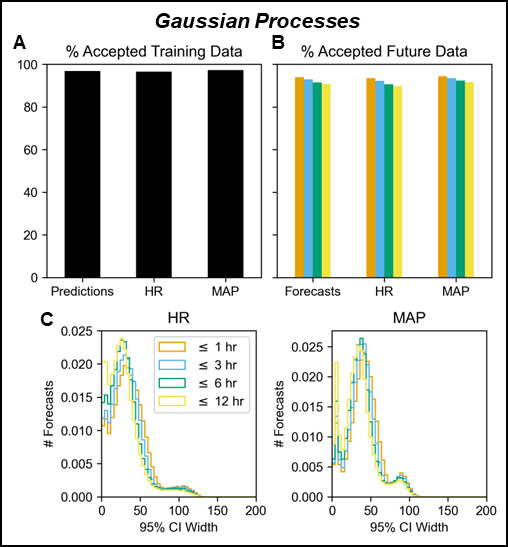}
    \caption{Group-level performance analysis of simulated clinical deployments using the alternative Gaussian Process approach in retrospective analysis. Deployments were simulated for 8 to 12 hours of clinical time with updated forecasts at 5-minute intervals for each of 500 excerpts in the Vasopressor (left) and No Vasopressor (right) groups. \textbf{(A)} Fraction of heart rate (“HR”), mean arterial pressure (“MAP”), and all (“Predictions”) training data within $Q_{0.05}$ for Vasopressor patients. \textbf{(B)} Fraction of heart rate, mean arterial pressure, and all (“Forecasts”) future data within $Q_{0.05}$ up to 1h (orange), 3h (blue), 6h (green), and 12h (yellow) of future time for Vasopressor patients. \textbf{(C)} Width of $Q_{0.05}$ up to 1h (orange), 3h (blue), 6h (green), and 12h (yellow) of future time for Vasopressor patients.}
    \label{fig:Fig4}
\end{figure}

Using GPs for the Vasopressor group, all 71,393 attempted updates were successfully generated. Accepting training data as those within $Q_{0.05}$ of generated distributions, 96.50\% of 927,558 heart rate measurements and 97.25\% of 927,470 mean arterial pressure measurements were accepted (Figure \ref{fig:Fig4}A). Accepting future data within $Q_{0.05}$, we observed significantly higher accepted future data compared to the hybrid approach. 93.54\% to 89.89\% of future heart rate measurements within 1 hour to 12 hours of future time, respectively, were accepted using GPs for the Vasopressor group, as was 94.39\% to 91.70\% of future mean arterial pressure measurements (Figure \ref{fig:Fig4}B). However, we observed significantly higher uncertainty in GP forecasts as measured by $Q_{0.05}$ widths up to 12 hours of future time (Figure \ref{fig:Fig4}C). We observed trimodal distributions of forecast $Q_{0.05}$ widths, with minimum peaks at around 0 BPM/mmHg and maximum peaks around 100 BPM and 90 mmHg for heart rate and mean arterial pressure forecasts, respectively. 

\begin{figure}[!htb]
    \centering
    \includegraphics[width=\columnwidth]{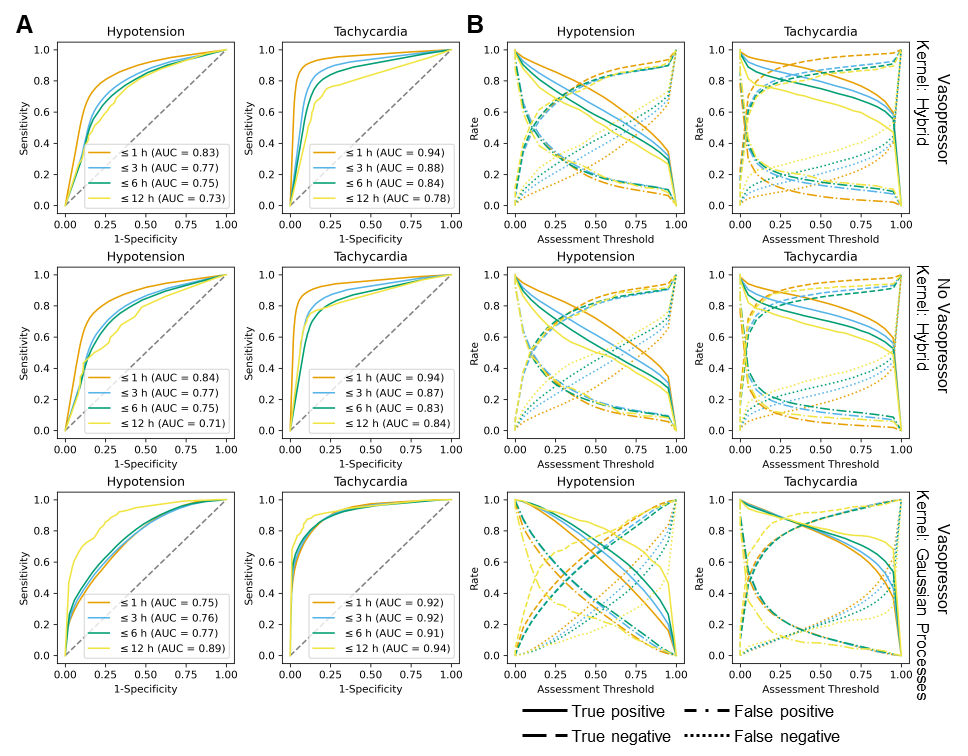}
    \caption{Comparative performance assessment across groups and approaches. \textbf{(A)} Receiver operating characteristic curves for accuracy of assessments of hypotension (left) and tachycardia (right) when using the hybrid approach for the Vasopressor (top) and No Vasopressor (middle) groups, and when using the alternative Gaussian process approach for the Vasopressor group (bottom). Curves are shown for assessments up to 1h (orange), 3h (blue) and 6h (green) of future time. Insets show area under the curve (AUC) for each maximum period of future time. \textbf{(B)} True positive rate (solid lines), true negative rate (dashed lines), false positive rate (dashed-dotted lines), and false negative rate (dashed lines) when predicting occurrence of hypotension (left) and tachycardia (right) for assessment probabilities above an assessment threshold. Groups, kernels, and forecast periods are visualized the same as in panel A.}
    \label{fig:Fig5}
\end{figure}

To characterize performance of assessment outputs to predict observed conditions, we computed receiver operating characteristic (ROC) curves for forecasted tachycardia and hypotension over up to 1, 3 and 6 hours of future times using the hybrid and GP approaches (Figure \ref{fig:Fig5}A). We observed marginally better forecasting for the No Vasopressor group compared to the Vasopressor group using the hybrid approach. Using both kernels, forecasting tachycardia was better than forecasting hypotension. Forecasting both conditions was better earlier using the hybrid approach, whereas the GP approach was marginally better at forecasting both conditions later. The hybrid approach was better for forecasting both conditions compared to the GP approach. We then computed true and false positive and negative rates of predicting observed conditions while varying the assessment threshold above which an assessment probability is understood as a prediction of the corresponding condition (Figure \ref{fig:Fig5}B). We found that the difference between true and false rates decreases with increasing forecast period. We also found that those differences are generally greater for the hybrid approach compared to the GP approach when assessing hypotension, and marginal when assessing tachycardia. Importantly, outputs shown in Figure \ref{fig:Fig5}B map assessments to expected clinical performance and unit-level strategies (e.g., thresholds that tend to produce more false positives or false negatives). 

To compare performance against a persistence baseline, we calculate sensitivity, specificity, false positive rate, false negative rate that may be directly compared with the ROC curves in Figure~\ref{fig:Fig5}A, as well as percent of false positives, negatives, and correct predictions. Results are displayed in Table S3.

\begin{table}[!htb]
\centering
\caption{Comparison with the hypotension prediction index (HPI) for forecasting hypotension in critical care patients with septic shock.}
\label{tab:hpi_comparison}
\small
\renewcommand{\arraystretch}{0.9}
\begin{tabular}{|l|l|l|l|}
\hline
& \multicolumn{3}{l|}{\textit{Hypotension ROC AUC}} \\ \hline
Forecast Period (min.) & 5 & 10 & 15 \\ \hline
HPI & 0.817 & 0.7867 & 0.753 \\ \hline
Hybrid -- Vasopressor & \textbf{0.95} & \textbf{0.94} & \textbf{0.92} \\ \hline
Hybrid -- No Vasopressor & \textbf{0.95} & \textbf{0.94} & \textbf{0.93} \\ \hline
\end{tabular}
\end{table}

To attempt to contextualize our approach for forecasting hypotension in ICU patients with septic shock, we compared its performance to the Hypotension Prediction Index (HPI), a proprietary algorithm and commercial product originally developed for intraoperative hypotension and recently assessed in critical care settings, our intended operational environment and use case. A recent study reported HPI performance for predicting hypotension at 5, 10, and 15 minutes before hypotension onset \cite{Khwannimit_2025}. We applied the similar forecasting intervals to both the vasopressor and no vasopressor groups, using ROC AUC as reported in published literature as an approximate comparison metric. Both HPI and our approach demonstrated the highest accuracy for a 5-minute forecast period, with performance declining as the forecast period increased (Table \ref{tab:hpi_comparison}, Supplementary Figure S2). HPI achieved AUC values ranging from 0.817 at 5 minutes to 0.753 at 15 minutes, whereas our method approached AUCs between 0.95 (5 minutes, both groups) and 0.92 (15 minutes, Vasopressor group). Notably, the HPI AUC for a 15-minute forecast period was approximately equal to the AUC of our approach for a 6-hour forecast period (Figure \ref{fig:Fig5}A). We recognize that our ability to directly compare and make conclusions against the HPI is limited as ROC AUC metrics for each were computed on data from different patients from different healthcare systems. Additionally, our study remains a simulated work on retrospective data at this time rather than a deployed clinical solution. However, the metrics reported in Table \ref{tab:hpi_comparison}, Supplementary Figure S2 allow us to view our approach in the context of another methodology that may be considered "state of the art" and currently on the market for use in the real-world clinical environment.

\begin{figure}[!htb]
    \centering
    \includegraphics[width=\columnwidth]{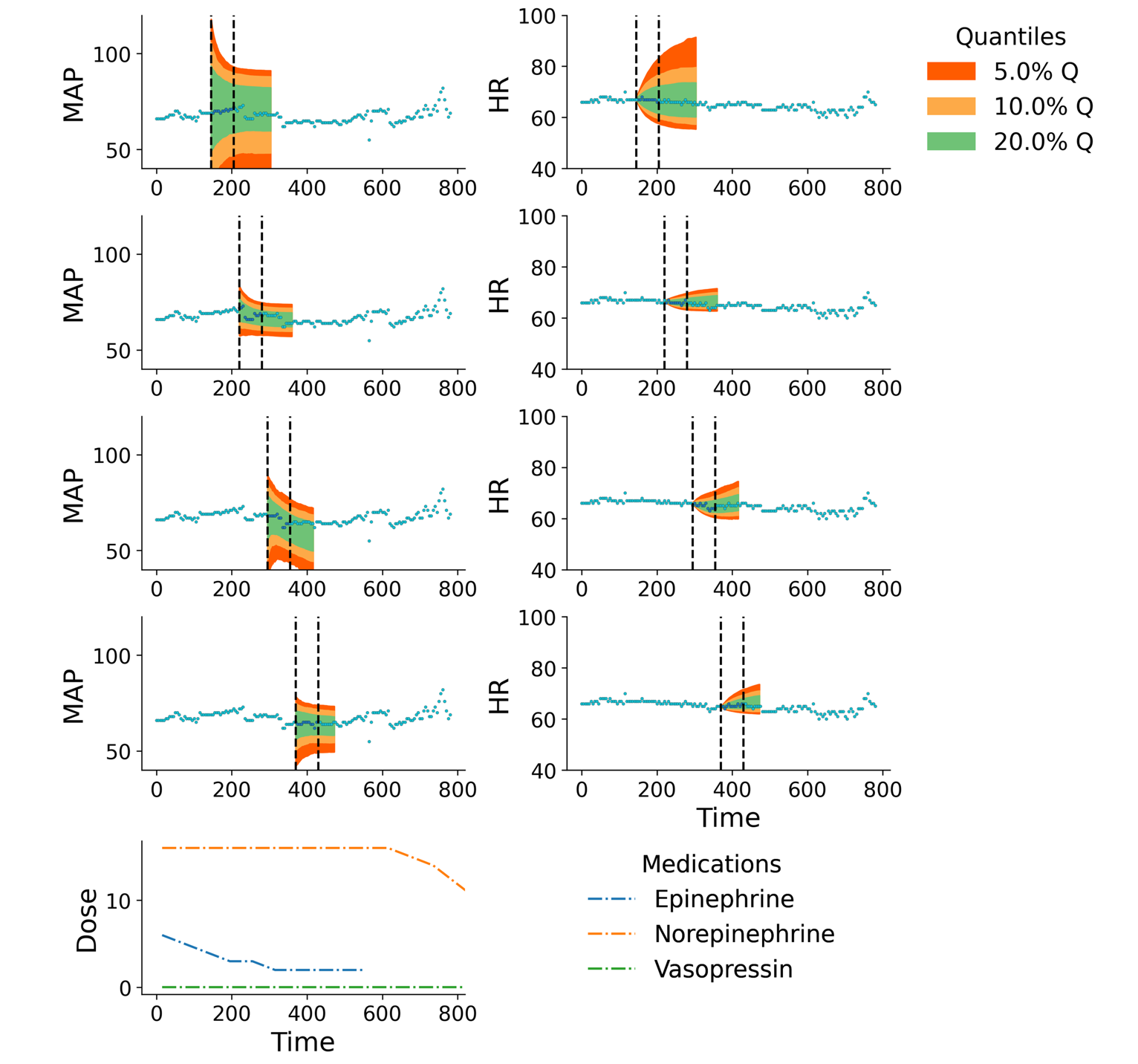}
    \caption{Medical digital twin demonstration for a single representative subject. A sliding window of heart rate (HR) and mean arterial pressure (MAP) data is provided to the digital twin system to produce sequential forecasts for MAP (left) and HR (right) with calculated risk of physiological outcomes of interest (tachycardia, hypotension). The subject’s medication time history is also provided for reference.}
    \label{fig:Fig6}
\end{figure}

To demonstrate a use case of the digital twin, we evaluated accuracy of predicting the recorded physiological conditions of hypotension and tachycardia for an individual from the Vasopressor group. A detailed view of the case is provided in Figure \ref{fig:Fig6} alongside their medication time history. We map computed risk of conditions above a specified threshold to predictions of physiological conditions of tachycardia and hypotension, as done for outputs shown in Figure \ref{fig:Fig5}. Predictions were generated for 1-, 3-, and 6-hour forecasts of future time at every update of the digital twin. To demonstrate a possible clinical strategy, assessment thresholds for predicting conditions were selected to maximize true positive and negative rates based on results from the Vasopressor group (i.e., the intersection of true positive and negative rate curves in Figure \ref{fig:Fig5}B). 

Thresholds and summary performance statistics for forecasting individual conditions are shown in Table \ref{tab:case_study_metrics}. Comparing predictions and observations of hypotension and tachycardia, the digital twin correctly predicted whether hypotension would occur over 1-, 3-, and 6-hour periods for 71\%, 73\%, and 70\% of predictions, respectively, and correctly predicted whether tachycardia would occur (which never occurred for this individual) for 100\% of predictions. For incorrect predictions of hypotension, 1-hour forecasts included similar incidence of false positives (16\%) and false negatives (13\%), 3-hour forecasts included twice as many false negatives (18\%) as false positives (9\%), and 6-hour forecasts only included false negatives (30\%). 

\begin{table}[!htb]
\centering
\caption{Case study settings and performance metrics for predicting hypotension and tachycardia over 1, 3, and 6 hours of future time. Threshold values indicate the lower bound above which the risk of a condition is interpreted as a prediction that the condition will occur over the forecast period (e.g., risk of hypotension within 60 minutes of future time above 0.4022 predicts impending hypotension within 60 minutes).}
\label{tab:case_study_metrics}
\renewcommand{\arraystretch}{0.9}
\resizebox{\columnwidth}{!}{%
\begin{tabular}{|l|l|l|l|l|l|l|}
\hline
& \multicolumn{3}{l|}{\textit{Hypotension}} & \multicolumn{3}{l|}{\textit{Tachycardia}} \\ \hline
Threshold & 0.4022 & 0.3500 & 0.2938 & 0.3055 & 0.3300 & 0.2758 \\ \hline
Forecast Period (min.) & 60 & 180 & 360 & 60 & 180 & 360 \\ \hline
\# Total Observations & 134 & 110 & 74 & 134 & 110 & 74 \\ \hline
\# Correct Predictions & 95 & 80 & 52 & 134 & 110 & 74 \\ \hline
\# False Positives & 22 & 10 & 0 & 0 & 0 & 0 \\ \hline
\# False Negatives & 17 & 20 & 22 & 0 & 0 & 0 \\ \hline
\% Correct Predictions & 71\% & 73\% & 70\% & 100\% & 100\% & 100\% \\ \hline
\% False Positives & 16\% & 9\% & 0\% & 0\% & 0\% & 0\% \\ \hline
\% False Negatives & 13\% & 18\% & 30\% & 0\% & 0\% & 0\% \\ \hline
\end{tabular}%
}
\end{table}

\section{Discussion}

In this work, we delivered an approach for real-time continuous patient monitoring and forecasting. Forecasting includes quantified uncertainty and probabilities of future adverse health states. Importantly, forecasts include inference of unknown patient physiology according to a mechanistic physiological model, a key feature of our hybrid approach that integrates mathematical modeling and machine learning. Our approach includes accuracy quantification, enabling a technology that can report when it cannot describe a patient. Methodologically, our approach demonstrates a framework for adapting deterministic ordinary differential equation-based models as digital twins of relevant human physiology. This innovation is notable because we can forecast the behavior of a complex stochastic biological system given 1) a seemingly insufficient amount of data and 2) a deterministic mathematical model that was not developed for real-time forecasting with uncertainty. 

Our approach performs bayesian inference on top of an ordinary differential equations based mechanistic model. While neither mechanistic modeling or bayesian inference are novel concepts, the combination of the two and application towards physiological event forecasting is, to our knowledge, novel. Our method that continually forecasts using incoming data may be considered a method of data assimilation. The iterative bayesian procedure we leverage in our hybrid modeling method is within the domain of bayesian filtering. Compared with state-space modeling, our method has the advantage that we are encoding known physiology through the use of the mechanistic model backbone whereas a purely data-driven state-space model may learn ad-hoc relationships that are difficult to interpret and may not accurately represent established understanding of existing physiology. 

We demonstrated our approach on retrospective ICU septic shock patient data that would be targeted in deployment. In such applications, inputs and outputs for clinical applications are clear. A data stream from a patient continuously provides new data, triggering an update to our forecasting routines. Outputs of our forecasting routines indicate likely future health states, clinical risk of future adverse health states (Figure \ref{fig:Fig2}) and an assessment of how accurately the patient is currently represented (Figure \ref{fig:Fig3}, Figure \ref{fig:Fig4}). These outputs present two clear ICU applications: First, a patient monitoring system could map accuracy and risk assessment outputs to alarm thresholds, providing lead times for monitoring and preventative intervention on the order of hours (e.g., high prediction accuracy and high probability of hypovolemia in the next six hours, Figure \ref{fig:Fig5}). Second, intervention scenarios could incorporate forecasted future health states as factors driving intervention approach (e.g., high probability of low total peripheral resistance vs. low end diastolic volume). 

To fully contextualize the findings of the present study, it is important to consider several methodological and biological limitations inherent to the study design. The present model was developed and validated using an extensive, retrospectively collected, de-identified database. While the above enabled access to a substantial and heterogeneous patient cohort, such databases limit control over available clinical management variables and preclude insight into individualized treatment decisions, provider preferences, and undocumented interventions, which may reduce generalizability to real-world bedside deployment. There is also a risk of implicit dataset bias, including provider preferences, institution-specific practices, coding variability, or demographic-specific elements, which may impact the generalizability of findings across populations and health systems. Our excerpt selection criteria required vitals monitoring with high temporal resolution approaching "ideal" data. We recognize that this selection criteria potentially omits patients who were admitted to the ICU environment without monitoring or who may be relatively more ill or medically complex. We also recognize Norepinephrine as the established recommended first-line vasopressor therapy. Excerpts from the No Vasopressor group who were not treated with norepinephrine may have been managed outside of surviving sepsis recommendations, which may be considered the standard of care, or may have been treated for conditions other than septic shock at the time of medication administration. Additionally, doses of vasopressin appear relatively small in our dataset which may limit the generalizability of findings on our selected cohort of excerpts. Furthermore, our cohort identification relied heavily on ICD-9 and ICD-10 diagnostic codes. This approach primarily captures patients admitted with an explicit administrative diagnosis of septic shock, heavily depending on accurate and consistent medical coding. While using criteria such as the SEPSIS-3 defining clinical criteria \cite{Singer_2016} would allow for more accurate characterization, retrospectively applying the SEPSIS-3 criteria across a large database like eICU presents prohibitive methodological challenges. Accurate retrospective identification using SEPSIS-3 requires precise timestamps for 'suspected infection' (e.g., linked timing of blood cultures and broad-spectrum antibiotic administration) alongside continuous, high-fidelity streams of all Sequential Organ Failure Assessment (SOFA) score components, including reliable Glasgow Coma Scale (GCS) charting, PaO2/FiO2 ratios, and regular laboratory values. In large, multi-center, de-identified databases, these specific clinical variables are frequently missing, sparsely sampled, or inconsistently charted across different institutions. Therefore, while relying on strict ICD coding likely excluded many patients who met clinical definitions, explaining our comparatively small final cohort of approximately 500 patients compared to the real-world expectation that septic shock accounts for roughly \qty{5}{\percent} of all ICU admissions \cite{Kumar2013, Lakbaretal2022}, the strategy implemented in this manuscript allowed for more precise characterization in the setting of a deidentified database. Attempting to approximate SEPSIS-3 criteria with incomplete retrospective data would have risked introducing bias and/or misclassification. 

Since selection criteria necessitated high-temporal resolution vitals, approaching 'ideal' continuous data, the cohort in this study may not fully represent a live clinical environments. In real-world ICU settings, continuous monitoring is frequently interrupted by patient transports, routine nursing interventions, or sensor artifacts, resulting in fragmented EHR flowsheet data. By excluding excerpts with significant missingness to train the model, our dataset inherently selects for more controlled clinical periods. This filter may inadvertently exclude more complex or critically unstable patients during acute crises, a time when accurate data capture often breaks down. Consequently, the strict data selection in the present study may not perfectly reflect real-world bedside conditions. While this level of data curation was necessary for initial model development, future prospective models will need to demonstrate robustness against the routine data sparsity, charting delays, and artifact noise inherent to real-world clinical workflows.

Prospective validation in diverse patient cohorts under real-time operational constraints will be a critical next step toward establishing the clinical utility of these models in practice in future work. Additionally, our work to date forecasts the likelihood of particular adverse outcomes at a future point in time given the patient's current state and recent history. Because our hybrid modeling framework builds upon mechanistic models, forecasting or actively simulating the response of potential treatment strategies would be a viable and impactful future effort. 

The current state of practice for blood-pressure management and patient stabilization within intensive and critical care units is predominantly reactionary, with clinicians monitoring invasive arterial waveforms and other vital sign monitoring outputs to intermittently adjust vasopressor dosing, fluid administration, and adjunctive agents in response to observed drops below fixed, predetermined targets to maintain adequate end-organ perfusion \cite{Evans_2021}. Despite these guideline-based thresholds, the management of MAP reductions to below 65 mmHg remains largely reactive, with interventions occurring after relative episodes or trends toward hypotension. This minimum threshold is recommended in the Surviving Sepsis Guidelines by multiple professional societies, including the Infectious Diseases Society of America and Society of Critical Care Medicine, as MAP is a critical determinant of tissue blood flow. When MAP falls below approximately 65 mmHg, organ perfusion, particularly that of the kidneys, declines in a near-linear fashion, thereby increasing the risk of ischemic injury, organ dysfunction, myocardial injury, and in-hospital mortality \cite{Maheshwari_2018,Li_2024,Dunser_2009}.

The impact of predictive technologies would enable clinicians to shift this paradigm to anticipatory management, rather than a reactionary approach, once thresholds have been surpassed. The ability to receive early warnings and predictive risk of impending episodes of hypotension or decompensation would not only enable earlier evaluation and titration of clinical interventions, thus minimizing the time spent at suboptimal physiologic parameters, but also prompt critical reflection on which patients require more immediate evaluation in a setting often constrained by limited allocation of critical care resources. Though the majority of existing literature evaluating real-time hypotension prediction modeling systems is derived from operating room data, several studies have demonstrated that these early-detection machine learning models reduce the time-weighted average and duration of hypotension intraoperatively, supporting its clinical applicability for real-time feedback loops that could translate to critical care settings with the use of continuous arterial waveforms and laboratory data \cite{Wijnberge_2020}. These methods may also be applied to other patient settings beyond the intensive care units. As mentioned above, refinement of these methods may continue to optimize care within the operating room and procedural suites, as these areas routinely utilize continuous waveform monitoring. Early risk stratification for shock and sepsis may also improve triage, resuscitation, and monitored bed placement within Emergency Departments, as well as facilitate more efficient triage and rapid response activation on stepdown and acute care units, where resources are often even more constrained. 

The intensive care setting provides an opportunity for obtaining high-temporal resolution, real-time physiological data alongside similarly detailed documentation of medical interventions. As the perioperative environment shares many of the same characteristics that make the ICU well-suited for detailed physiologic modeling, this technology also holds considerable promise for applications within the field of anesthesia. The anesthetic environment presents an ideal setting for the application of MDTs, given the continuous stream of high-fidelity physiologic data and monitoring, as well as the predictable effects of anesthetic and vasoactive agents. The current literature has described established pharmacokinetic-pharmacodynamic modeling and closed-loop control systems such as the Marsh, Schnider, and Elleveld target-controlled infusion models, which aim to optimize drug titration by automatically adjusting drug infusion rates to maintain user-selected plasma or effect size concentrations \cite{Kuizenga_2016,Vandemoortele_2022,Absalom_2009}. Given the extensive intraoperative monitoring that occurs during general anesthesia, MDT models have the potential to expand upon such systems and extend physiologic forecasting to simulate more individualized responses in hemodynamics, oxygenation, ventilation, and intraoperative interventions by integrating patient-specific models with machine learning algorithms \cite{Hatib_2018,Cannesson_2019,Le_Gall_2020}. In addition to real-time drug titration and intraoperative anesthetic planning, predictive analytics and MDTs represent a promising application when considering induction strategies for anesthesia, where abrupt changes in preload, afterload, and autonomic tone may precipitate hypotension \cite{Wijnberge_2020}. Beyond direct clinical utility, MDTs also have potential to serve a valuable role in medical education, allowing for simulation-based instruction for anesthesia trainees that incorporates patient-specific physiologic characteristics in the exploration of optimal induction strategies and intraoperative decision making.

Over the past several decades, the field of critical care medicine has demonstrated an adaptiveness and evolution with newer approaches to patient care, acclimating to developing technologies and contemporary medical literature as opposed to relying on often lagging consensus guidelines \cite{Su_2025,Vincent_2015,Marik_2011}. Machine learning in the ICU and in sepsis management may help clinicians in early recognition of a decompensating patient \cite{Cutler_2020}.

This study has demonstrated potential use as a tool with both screening and prognostication capabilities for septic patients, depending on the desired sensitivity and specificity of the data. Early recognition of non-responding patients may help the clinician have an increased level of awareness and improve early goal directed therapy. Viewing this technology not as an authoritarian device dictating patient care, but as a predictive tool, similar to previous management devices used in the ICU \cite{Vergnaud_2015}, will help prevent information overload, alarm fatigue and lack of development of critical thinking, especially with younger learners and trainees \cite{Khairat_2025,Richards_2020}.

The mechanistic mathematical model used in this study captures features at the organ (heart) and organism level (circulation). It does not consider features that characterize immune system status or events in other organs. Including such features might improve the forecast accuracy and informativeness. Such an addition would likely require the extension of the model to additional spatial or temporal scales. For instance, a key component of shock is the evidence of end organ injury as a result of decreased tissue perfusion. Clinicians may observe such evidence through routine blood markers such as creatinine, lactate, or liver function tests. Multi-scale extension of the mechanistic model may directly model physiological processes described by these markers \cite{Knapp_2025}. While such model extensions might improve forecasting accuracy, they would also increase the computational complexity of the model, compromising the ability to use it for real-time forecasts. One way to mitigate increased computational complexity is to train an appropriate surrogate model, for instance an artificial neural network of some kind, on the multiscale mechanistic model for use in the actual application \cite{Fonseca_2025}.

\section{Conclusion}

Our findings demonstrate that a mechanistic-model–based digital twin that is updated through iterative Bayesian inference can accurately forecast clinically important cardiovascular deterioration in septic shock. By achieving strong predictive performance for hypotension and tachycardia and outperforming an existing clinical forecasting tool, our framework highlights the potential for proactive, individualized management in the ICU. Ultimately, our approach represents a meaningful advance toward real‑time, personalized decision support for patients with septic shock.

\section{Acknowledgments}

The authors thank Andrew Bryant for insightful discussion on digital twins in ICU applications. The authors acknowledge the University of Florida Information Technology Research Computing for providing computational resources and support that have contributed to the research results reported in this publication. The authors acknowledge computing resources provided by the University of Florida Emerging Pathogens Institute, Prof. Geoffrey Fox, and Prof. Shayn Peirce for providing access to the University of Virginia high performance computing resource allocations to generate the research results in this publication. 

Opus 5.5 (Anthropic) was used to assist with drafting the labels and creating the artwork for Figures 1A and S1. The authors reviewed and approved the final figure and take responsibility for its content.

\section{Funding Declaration}

TC acknowledges support from NIH Grant T32GM156694-01 and the University of Virginia Comprehensive Cancer Center. LSV was supported by grants from the National Institutes of Health nos. R01HL169974, and K25AI175668. The work of RL was partially supported by Grants R01 AI135128, and R01 HL169974 from the National Institutes of Health. 

\section{Author Contributions}

TC contributed to project conceptualization, data curation, formal analysis, performing experiments, methodological design and development, design and development of software implementations, results visualization, and writing the manuscript. ER contributed to project conceptualization, data curation, performing experiments, methodological design and development, results visualization, and writing the manuscript. CV contributed to project conceptualization, data curation, performing experiments, and design and development of software implementations. HK contributed to formal analysis, performing experiments, methodological design and development, design and development of software implementations, and writing the manuscript. LSV contributed to project conceptualization, formal analysis, methodological design and development, results visualization, and writing the manuscript. RL contributed to project conceptualization, provision of computing resources, and writing the manuscript. AA contributed to project conceptualization, methodological design and development, and writing the manuscript. BM contributed to project conceptualization, methodological design and development, and writing the manuscript. TJS contributed to project conceptualization, data curation, formal analysis, performing experiments, methodological design and development, administered the project, design and development of software implementations, validation of software implementations, results visualization, and writing the manuscript.

\ifCLASSOPTIONcaptionsoff
  \newpage
\fi

\bibliographystyle{IEEEtran}
\bibliography{bib}

\begin{thebibliography}{10}
\providecommand{\url}[1]{#1}
\csname url@samestyle\endcsname
\providecommand{\newblock}{\relax}
\providecommand{\bibinfo}[2]{#2}
\providecommand{\BIBentrySTDinterwordspacing}{\spaceskip=0pt\relax}
\providecommand{\BIBentryALTinterwordstretchfactor}{4}
\providecommand{\BIBentryALTinterwordspacing}{\spaceskip=\fontdimen2\font plus
\BIBentryALTinterwordstretchfactor\fontdimen3\font minus
  \fontdimen4\font\relax}
\providecommand{\BIBforeignlanguage}[2]{{%
\expandafter\ifx\csname l@#1\endcsname\relax
\typeout{** WARNING: IEEEtran.bst: No hyphenation pattern has been}%
\typeout{** loaded for the language `#1'. Using the pattern for}%
\typeout{** the default language instead.}%
\else
\language=\csname l@#1\endcsname
\fi
#2}}
\providecommand{\BIBdecl}{\relax}
\BIBdecl

\bibitem{Weigl_2022}
W.~Weigl, J.~Adamski, D.~Onichimowski, P.~Nowakowski, and B.~Wagner, ``Methods
  of assessing fluid responsiveness in septic shock patients: a narrative
  review.'' \emph{Anaesthesiology intensive therapy}, vol.~54, no.~2, p.
  175–183, 2022.

\bibitem{Carlos_Sanchez_2023}
E.~Carlos~Sanchez, M.~R. Pinsky, S.~Sinha, R.~C. Mishra, A.~J. Lopa, and
  R.~Chatterjee, ``Fluids and early vasopressors in the management of septic
  shock: do we have the right answers yet?'' \emph{Journal of critical care
  medicine (Universitatea de Medicina si Farmacie din Targu-Mures)}, vol.~9,
  no.~3, p. 138–147, Jul 2023.

\bibitem{Shi_2020}
R.~Shi, O.~Hamzaoui, N.~De~Vita, X.~Monnet, and J.-L. Teboul, ``Vasopressors in
  septic shock: which, when, and how much?'' \emph{Annals of translational
  medicine}, vol.~8, no.~12, p. 794, Jun 2020.

\bibitem{Bjornsson_2019}
B.~Björnsson, C.~Borrebaeck, N.~Elander, T.~Gasslander, D.~R. Gawel,
  M.~Gustafsson, R.~Jörnsten, E.~J. Lee, X.~Li, S.~Lilja, and et~al.,
  ``Digital twins to personalize medicine.'' \emph{Genome Medicine}, vol.~12,
  no.~1, p.~4, Dec 2019.

\bibitem{Laubenbacher_2024}
R.~Laubenbacher, B.~Mehrad, I.~Shmulevich, and N.~Trayanova, ``Digital twins in
  medicine.'' \emph{Nature Computational Science}, vol.~4, no.~3, p. 184–191,
  Mar 2024.

\bibitem{National_Academies_2024}
{National Academies of Sciences, Engineering, and Medicine}, \emph{Foundational
  research gaps and future directions for digital twins}, ser. The National
  Academies Collection: Reports funded by National Institutes of Health.\hskip
  1em plus 0.5em minus 0.4em\relax National Academies Press (US), Mar 2024.

\bibitem{Kovatchev_2019}
B.~Kovatchev, ``A century of diabetes technology: signals, models, and
  artificial pancreas control.'' \emph{Trends in Endocrinology and Metabolism},
  vol.~30, no.~7, p. 432–444, Jul 2019.

\bibitem{Brown_2019}
S.~A. Brown, B.~P. Kovatchev, D.~Raghinaru, J.~W. Lum, B.~A. Buckingham, Y.~C.
  Kudva, L.~M. Laffel, C.~J. Levy, J.~E. Pinsker, R.~P. Wadwa, and et~al.,
  ``Six-month randomized, multicenter trial of closed-loop control in type 1
  diabetes.'' \emph{The New England Journal of Medicine}, vol. 381, no.~18, p.
  1707–1717, Oct 2019.

\bibitem{Shang_2019}
J.~K. Shang, M.~Esmaily, A.~Verma, O.~Reinhartz, R.~S. Figliola, T.-Y. Hsia,
  J.~A. Feinstein, and A.~L. Marsden, ``Patient-specific multiscale modeling of
  the assisted bidirectional glenn.'' \emph{The Annals of Thoracic Surgery},
  vol. 107, no.~4, p. 1232–1239, Apr 2019.

\bibitem{Masison_2021}
J.~Masison, J.~Beezley, Y.~Mei, H.~Ribeiro, A.~C. Knapp, L.~Sordo~Vieira,
  B.~Adhikari, Y.~Scindia, M.~Grauer, B.~Helba, and et~al., ``A modular
  computational framework for medical digital twins.'' \emph{Proceedings of the
  National Academy of Sciences of the United States of America}, vol. 118,
  no.~20, May 2021.

\bibitem{Sego_2020}
T.~J. Sego, J.~O. Aponte-Serrano, J.~Ferrari~Gianlupi, S.~R. Heaps,
  K.~Breithaupt, L.~Brusch, J.~Crawshaw, J.~M. Osborne, E.~M. Quardokus, R.~K.
  Plemper, and et~al., ``A modular framework for multiscale, multicellular,
  spatiotemporal modeling of acute primary viral infection and immune response
  in epithelial tissues and its application to drug therapy timing and
  effectiveness.'' \emph{PLoS Computational Biology}, vol.~16, no.~12, p.
  e1008451, Dec 2020.

\bibitem{Bottcher_2024}
L.~Böttcher, L.~L. Fonseca, and R.~C. Laubenbacher, ``Control of medical
  digital twins with artificial neural networks,'' \emph{arXiv}, 2024.

\bibitem{Garber_2022}
L.~Garber, S.~Khodaei, and Z.~Keshavarz-Motamed, ``The critical role of lumped
  parameter models in patient-specific cardiovascular simulations,''
  \emph{Archives of Computational Methods in Engineering}, vol.~29, no.~5, p.
  2977–3000, Aug 2022.

\bibitem{Pollard_2018}
T.~J. Pollard, A.~E.~W. Johnson, J.~D. Raffa, L.~A. Celi, R.~G. Mark, and
  O.~Badawi, ``The eicu collaborative research database, a freely available
  multi-center database for critical care research.'' \emph{Scientific data},
  vol.~5, p. 180178, Sep 2018.

\bibitem{Gelman_2014}
A.~Gelman, J.~Hwang, and A.~Vehtari, ``Understanding predictive information
  criteria for bayesian models,'' \emph{Statistics and Computing}, vol.~24,
  no.~6, p. 997–1016, Nov 2014.

\bibitem{Homan_2014}
M.~D. Homan and A.~Gelman, ``The no-u-turn sampler: adaptively setting path
  lengths in hamiltonian monte carlo,'' \emph{J. Mach. Learn. Res.}, vol.~15,
  no.~1, p. 1593–1623, Jan 2014.

\bibitem{Vehtari_2020}
A.~Vehtari, A.~Gelman, D.~Simpson, B.~Carpenter, and P.-C. Bürkner,
  ``Rank-normalization, folding, and localization: An improved r-hat for
  assessing convergence of mcmc,'' \emph{Bayesian Analysis}, Jul 2020.

\bibitem{Fu_2022}
Y.~Fu, H.~Taghvafard, M.~M. Said, E.~I. Rossman, T.~A. Collins,
  S.~Billiald-Desquand, D.~Leishman, P.~H. van~der Graaf, J.~G.~C. van Hasselt,
  and N.~Snelder, ``A novel cardiovascular systems model to quantify drugs
  effects on the inter-relationship between contractility and other hemodynamic
  variables.'' \emph{CPT: pharmacometrics \& systems pharmacology}, vol.~11,
  no.~5, p. 640–652, May 2022.

\bibitem{Cain_2009}
P.~A. Cain, R.~Ahl, E.~Hedstrom, M.~Ugander, A.~Allansdotter-Johnsson,
  P.~Friberg, and H.~Arheden, ``Age and gender specific normal values of left
  ventricular mass, volume and function for gradient echo magnetic resonance
  imaging: a cross sectional study.'' \emph{BMC medical imaging}, vol.~9, p.~2,
  Jan 2009.

\bibitem{Klingensmith_2016}
M.~E. Klingensmith, \emph{The Washington manual of surgery}, 7th~ed.\hskip 1em
  plus 0.5em minus 0.4em\relax Wolters Kluwer, 2016.

\bibitem{Inuzuka_2018}
R.~Inuzuka, S.~Hsu, R.~J. Tedford, and H.~Senzaki, ``Single-beat estimation of
  right ventricular contractility and its coupling to pulmonary arterial load
  in patients with pulmonary hypertension.'' \emph{Journal of the American
  Heart Association}, vol.~7, no.~10, May 2018.

\bibitem{Singer_2016}
M.~Singer, C.~S. Deutschman, C.~W. Seymour, M.~Shankar-Hari, D.~Annane,
  M.~Bauer, R.~Bellomo, G.~R. Bernard, J.-D. Chiche, C.~M. Coopersmith, and
  et~al., ``The third international consensus definitions for sepsis and septic
  shock (sepsis-3).'' \emph{The Journal of the American Medical Association},
  vol. 315, no.~8, p. 801–810, Feb 2016.

\bibitem{Shankar_2016}
M.~Shankar-Hari, G.~S. Phillips, M.~L. Levy, C.~W. Seymour, V.~X. Liu, C.~S.
  Deutschman, D.~C. Angus, G.~D. Rubenfeld, M.~Singer, and S.~D.~T. Force,
  ``Developing a new definition and assessing new clinical criteria for septic
  shock: For the third international consensus definitions for sepsis and
  septic shock (sepsis-3).'' \emph{The Journal of the American Medical
  Association}, vol. 315, no.~8, p. 775–787, Feb 2016.

\bibitem{NLM_MeSH}
{National Library of Medicine}, ``Medical subject headings ({MeSH}),''
  \url{https://meshb.nlm.nih.gov/}, 2026.

\bibitem{Abril_2023}
O.~Abril-Pla, V.~Andreani, C.~Carroll, L.~Dong, C.~J. Fonnesbeck, M.~Kochurov,
  R.~Kumar, J.~Lao, C.~C. Luhmann, O.~A. Martin, and et~al., ``Pymc: a modern,
  and comprehensive probabilistic programming framework in python.''
  \emph{PeerJ. Computer science}, vol.~9, p. e1516, Sep 2023.

\bibitem{Bradbury_2018}
J.~Bradbury, R.~Frostig, P.~Hawkins, M.~J. Johnson, Y.~Katariya, C.~Leary,
  D.~Maclaurin, G.~Necula, A.~Paszke, J.~VanderPlas, S.~Wanderman-Milne, and
  Q.~Zhang, ``{JAX}: composable transformations of {Python}+{NumPy} programs,''
  \url{http://github.com/jax-ml/jax}, 2018.

\bibitem{Kidger_2022}
P.~Kidger, ``On neural differential equations,'' \emph{arXiv}, 2022.

\bibitem{Foreman_2022}
D.~Foreman-Mackey, S.~Yadav, R.~Tronsgaard, and Theorashid, ``dfm/tinygp:
  tinygp v0.2.1,'' \emph{Zenodo}, 2022.

\bibitem{Khwannimit_2025}
B.~Khwannimit, N.~Sathaporn, and V.~Vattanavanit, ``Ability of the hypotension
  prediction index to predict hypotension in patients with septic shock in the
  intensive care unit.'' \emph{Scientific Reports}, vol.~15, no.~1, p. 40478,
  Nov 2025.

\bibitem{Kumar2013}
A.~Kumar, ``An alternate pathophysiologic paradigm of sepsis and septic shock:
  Implications for optimizing antimicrobial therapy,'' \emph{Virulence},
  vol.~5, no.~1, pp. 80--97, 2014.

\bibitem{Lakbaretal2022}
I.~Lakbar, M.~Munoz, V.~Pauly, V.~Orleans, C.~Fabre, G.~Fond, J.-L. Vincent,
  L.~Boyer, and M.~Leone, ``Septic shock: incidence, mortality and hospital
  readmission rates in {French} intensive care units from 2014 to 2018,''
  \emph{Anaesthesia Critical Care \& Pain Medicine}, vol.~41, no.~3, p. 101082,
  2022.

\bibitem{Evans_2021}
L.~Evans, A.~Rhodes, W.~Alhazzani, M.~Antonelli, C.~M. Coopersmith, C.~French,
  F.~R. Machado, L.~Mcintyre, M.~Ostermann, H.~C. Prescott, and et~al.,
  ``Surviving sepsis campaign: international guidelines for management of
  sepsis and septic shock 2021.'' \emph{Critical Care Medicine}, vol.~49,
  no.~11, p. e1063–e1143, Nov 2021.

\bibitem{Maheshwari_2018}
K.~Maheshwari, B.~H. Nathanson, S.~H. Munson, V.~Khangulov, M.~Stevens,
  H.~Badani, A.~K. Khanna, and D.~I. Sessler, ``The relationship between icu
  hypotension and in-hospital mortality and morbidity in septic patients.''
  \emph{Intensive Care Medicine}, vol.~44, no.~6, p. 857–867, Jun 2018.

\bibitem{Li_2024}
L.~Li, S.~Qin, X.~Lu, L.~Huang, M.~Xie, and D.~Huang, ``Association between the
  mean perfusion pressure and the risk of acute kidney injury in critically ill
  patients with sepsis: a retrospective cohort study.'' \emph{BMC Infectious
  Diseases}, vol.~24, no.~1, p. 806, Aug 2024.

\bibitem{Dunser_2009}
M.~W. Dünser, J.~Takala, H.~Ulmer, V.~D. Mayr, G.~Luckner, S.~Jochberger,
  F.~Daudel, P.~Lepper, W.~R. Hasibeder, and S.~M. Jakob, ``Arterial blood
  pressure during early sepsis and outcome.'' \emph{Intensive Care Medicine},
  vol.~35, no.~7, p. 1225–1233, Jul 2009.

\bibitem{Wijnberge_2020}
M.~Wijnberge, B.~F. Geerts, L.~Hol, N.~Lemmers, M.~P. Mulder, P.~Berge,
  J.~Schenk, L.~E. Terwindt, M.~W. Hollmann, A.~P. Vlaar, and et~al., ``Effect
  of a machine learning-derived early warning system for intraoperative
  hypotension vs standard care on depth and duration of intraoperative
  hypotension during elective noncardiac surgery: The hype randomized clinical
  trial.'' \emph{The Journal of the American Medical Association}, vol. 323,
  no.~11, p. 1052–1060, Mar 2020.

\bibitem{Kuizenga_2016}
M.~H. Kuizenga, H.~E.~M. Vereecke, and M.~M. R.~F. Struys, ``Model-based drug
  administration: current status of target-controlled infusion and closed-loop
  control.'' \emph{Current Opinion in Anaesthesiology}, vol.~29, no.~4, p.
  475–481, Aug 2016.

\bibitem{Vandemoortele_2022}
O.~Vandemoortele, L.~N. Hannivoort, F.~Vanhoorebeeck, M.~M. R.~F. Struys, and
  H.~E.~M. Vereecke, ``General purpose pharmacokinetic-pharmacodynamic models
  for target-controlled infusion of anaesthetic drugs: A narrative review.''
  \emph{Journal of clinical medicine}, vol.~11, no.~9, Apr 2022.

\bibitem{Absalom_2009}
A.~R. Absalom, V.~Mani, T.~De~Smet, and M.~M. R.~F. Struys, ``Pharmacokinetic
  models for propofol--defining and illuminating the devil in the detail.''
  \emph{British Journal of Anaesthesia}, vol. 103, no.~1, p. 26–37, Jul 2009.

\bibitem{Hatib_2018}
F.~Hatib, Z.~Jian, S.~Buddi, C.~Lee, J.~Settels, K.~Sibert, J.~Rinehart, and
  M.~Cannesson, ``Machine-learning algorithm to predict hypotension based on
  high-fidelity arterial pressure waveform analysis.'' \emph{Anesthesiology},
  vol. 129, no.~4, p. 663–674, Oct 2018.

\bibitem{Cannesson_2019}
M.~Cannesson, I.~Hofer, J.~Rinehart, C.~Lee, K.~Subramaniam, P.~Baldi,
  A.~Dubrawski, and M.~R. Pinsky, ``Machine learning of physiological waveforms
  and electronic health record data to predict, diagnose and treat haemodynamic
  instability in surgical patients: protocol for a retrospective study.''
  \emph{BMJ Open}, vol.~9, no.~12, p. e031988, Dec 2019.

\bibitem{Le_Gall_2020}
A.~Le~Gall, F.~Vallée, K.~Pushparajah, T.~Hussain, A.~Mebazaa, D.~Chapelle,
  {\'E}.~Gayat, and R.~Chabiniok, ``Monitoring of cardiovascular physiology
  augmented by a patient-specific biomechanical model during general
  anesthesia. a proof of concept study.'' \emph{Plos One}, vol.~15, no.~5, p.
  e0232830, May 2020.

\bibitem{Su_2025}
J.~Su, X.~Tie, Y.~Wei, R.~Zhou, T.~Zou, Y.~Qin, X.~Zeng, Y.~Li, and W.~Yin,
  ``Critical care ultrasound: development, evolution, current and evolving
  clinical concepts in critical care medicine.'' \emph{Frontiers in medicine},
  vol.~12, p. 1622604, Aug 2025.

\bibitem{Vincent_2015}
J.-L. Vincent and J.~Creteur, ``Paradigm shifts in critical care medicine: the
  progress we have made.'' \emph{Critical Care}, vol. 19 Suppl 3, no. Suppl 3,
  p. S10, Dec 2015.

\bibitem{Marik_2011}
P.~E. Marik, ``Surviving sepsis: going beyond the guidelines.'' \emph{Annals of
  intensive care}, vol.~1, no.~1, p.~17, Jun 2011.

\bibitem{Cutler_2020}
N.~S. Cutler, ``Diagnosing sepsis: qsofa is not the tool we’re looking for.''
  \emph{The American Journal of Medicine}, vol. 133, no.~3, p. 265–266, Mar
  2020.

\bibitem{Vergnaud_2015}
E.~Vergnaud, C.~Vidal, J.~Verchère, J.~Miatello, P.~Meyer, P.~Carli, and
  G.~Orliaguet, ``Stroke volume variation and indexed stroke volume measured
  using bioreactance predict fluid responsiveness in postoperative children.''
  \emph{British Journal of Anaesthesia}, vol. 114, no.~1, p. 103–109, Jan
  2015.

\bibitem{Khairat_2025}
S.~Khairat, J.~Morelli, M.~H. Boynton, T.~Bice, J.~A. Gold, and S.~S. Carson,
  ``Investigation of information overload in electronic health records:
  protocol for usability study.'' \emph{JMIR research protocols}, vol.~14, p.
  e66127, Feb 2025.

\bibitem{Richards_2020}
J.~B. Richards, M.~M. Hayes, and R.~M. Schwartzstein, ``Teaching clinical
  reasoning and critical thinking: from cognitive theory to practical
  application.'' \emph{Chest}, vol. 158, no.~4, p. 1617–1628, Oct 2020.

\bibitem{Knapp_2025}
A.~Knapp, D.~A. Cruz, B.~Mehrad, and R.~C. Laubenbacher, ``Personalizing
  computational models to construct medical digital twins.'' \emph{Journal of
  the Royal Society, Interface}, vol.~22, no. 228, p. 20250055, Jul 2025.

\bibitem{Fonseca_2025}
L.~L. Fonseca, L.~Böttcher, B.~Mehrad, and R.~C. Laubenbacher, ``Optimal
  control of agent-based models via surrogate modeling.'' \emph{PLoS
  Computational Biology}, vol.~21, no.~1, p. e1012138, Jan 2025.

\end{thebibliography}
\clearpage
\onecolumn
\setcounter{figure}{0}
\setcounter{table}{0}
\renewcommand{\thefigure}{S\arabic{figure}}
\renewcommand{\thetable}{S\arabic{table}}
\renewcommand{\theHfigure}{S\arabic{figure}}
\renewcommand{\theHtable}{S\arabic{table}}

\begin{center}
{\Large\bfseries Supplementary Material}
\end{center}

\section*{Supplementary Figures}

\begin{figure}[!htbp]
\centering
\includegraphics[width=0.45\textwidth,height=0.45\textheight,keepaspectratio]{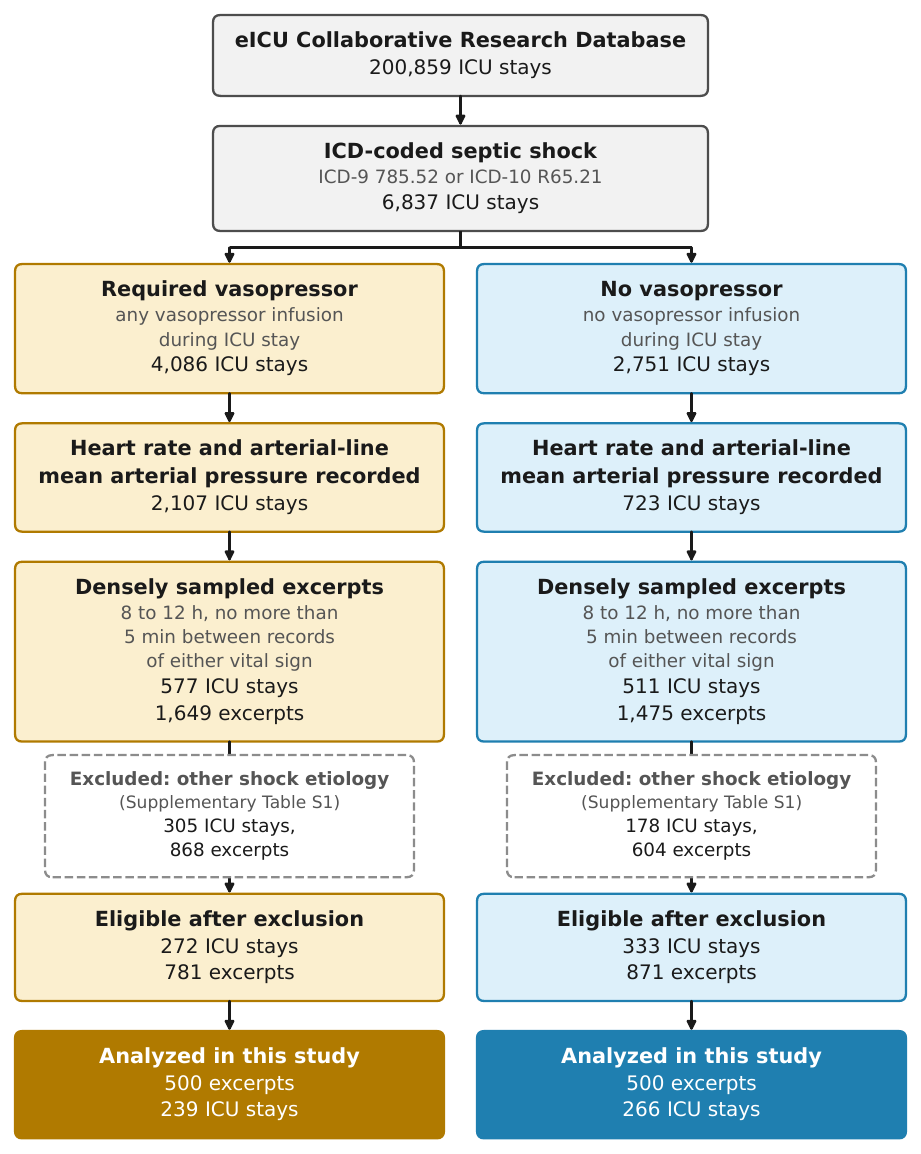}
\caption{Cohort selection flow for the retrospective analysis, showing the number of ICU stays and excerpts at each step for the required vasopressor and no vasopressor groups.}
\label{fig:S1_cohort_flow}
\end{figure}

\begin{figure}[!htbp]
\centering
\begin{minipage}[t]{0.5\textwidth}
\centering
\includegraphics[width=\linewidth]{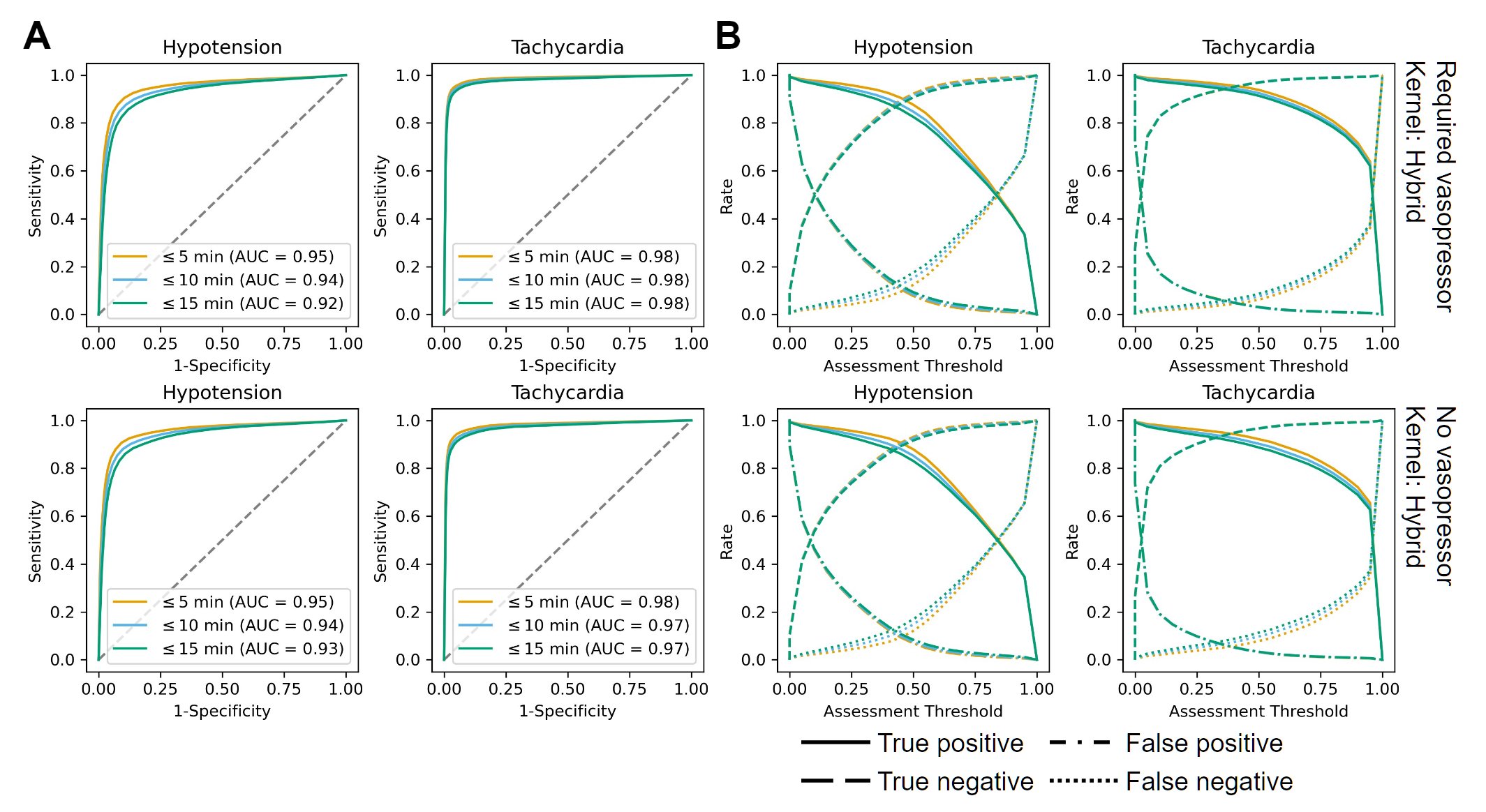}
\captionof{figure}{Receiver operating characteristic curves \textbf{(A)} and true positive, true negative, false positive, and false negative rates versus assessment threshold \textbf{(B)} for forecasting hypotension and tachycardia up to 5, 10, and 15 minutes of future time using the hybrid approach, for the required vasopressor (top) and no vasopressor (bottom) groups.}
\label{fig:S2_hpi_roc}
\end{minipage}\hfill
\begin{minipage}[t]{0.21\textwidth}
\centering
\includegraphics[width=\linewidth]{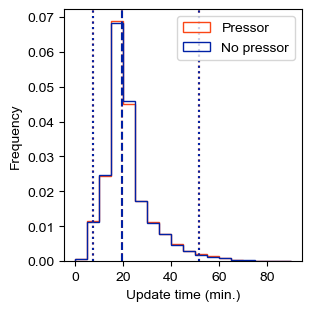}
\captionof{figure}{Distribution of the time to generate each profile update for the pressor and no pressor groups.}
\label{fig:S3_update_time}
\end{minipage}\hfill
\begin{minipage}[t]{0.21\textwidth}
\centering
\includegraphics[width=\linewidth]{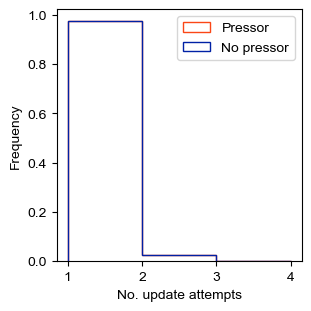}
\captionof{figure}{Distribution of the number of update attempts for the pressor and no pressor groups.}
\label{fig:S4_update_attempts}
\end{minipage}
\end{figure}

\needspace{3.5in}
\section*{Supplementary Tables}

\begin{center}
\captionof{table}{eICU subject exclusion codes.}
\label{tab:S1_exclusion_codes}
\scriptsize
\renewcommand{\arraystretch}{1.0}
\begin{tabular}{|p{3cm}|p{14.3cm}|}
\hline
\textbf{Exclusion Category} & \textbf{ICD-9 / ICD-10 Codes} \\ \hline
Anaphylaxis & \textbf{ICD-9:} 995.0, 999.8 \newline \textbf{ICD-10:} T80.5 \\ \hline
Cardiogenic shock & \textbf{ICD-9:} 038.9, 242.90, 276.1, 404.91, 404.93, 410.11, 410.21, 410.41, 410.51, 410.61, 410.70, 410.71, 410.90, 415.0, 424.0, 425.4, 425.7, 425.8, 428.0, 428.1, 428.20, 428.21, 428.22, 428.23, 428.30, 428.31, 428.32, 428.33, 428.40, 428.41, 428.42, 428.43, 785.51 \newline \textbf{ICD-10:} E05.90, E87.1, I11.0, I13.2, I21.09, I21.19, I21.29, I21.3, I21.4, I25.5, I26.0, I34.0, I42.0, I42.8, I43, I50.1, I50.20, I50.21, I50.22, I50.23, I50.30, I50.31, I50.32, I50.33, I50.40, I50.41, I50.42, I50.43, I50.9, R57.0, R65.20 \\ \hline
Hemorrhagic shock & \textbf{ICD-9:} 276.3, 276.52, 276.7, 415.19, 430, 431, 432.9, 456.0, 530.7, 530.82, 531.90, 532.90, 533.00, 533.90, 535.01, 573.9, 577.0, 578.9, 584.9, 784.2, 785.59, 786.3, 788.5, 789.5, 851.80, 852.00, 853.00, 996.82, 996.85, 998.11 \newline \textbf{ICD-10:} E86.1, E87.3, E87.5, I26, I60.9, I61.9, I62.9, I68.0, I85.01, I97.89, K22.8, K25.9, K26.9, K27.9, K76.9, K85.9, K92.2, M79.A3, N17.9, R04.9, R18.8, R34, R57.1, R58, S06.6, S06.9, S36.89, T86.00, T86.40, T88 \\ \hline
Hepatorenal syndrome & \textbf{ICD-9:} 572.4 \newline \textbf{ICD-10:} K76.7 \\ \hline
Neurogenic shock & \textbf{ICD-9:} 192.2, 192.9, 324.1, 336.0, 336.9, 342.90, 441.00, 518.5, 997.09 \newline \textbf{ICD-10:} C72.0, G06.1, G81.90, G95.0, G95.2, G95.9, I71.00, J96.00, T81.7 \\ \hline
Obstructive shock & \textbf{ICD-9:} 512.0, 512.1, 512.8 \newline \textbf{ICD-10:} J93.0, J93.1, J95.81 \\ \hline
Trauma & \textbf{ICD-9:} 344.00, 344.1, 345.90, 443.9, 518.1, 557.0, 682.9, 686.9, 692.9, 693.0, 694.4, 728.89, 780.01, 780.09, 781.99, 785.50, 801.00, 802.4, 802.8, 805.00, 805.2, 805.4, 807.00, 807.2, 807.4, 808.2, 808.8, 811.00, 812.00, 812.10, 813.00, 813.80, 813.90, 821.00, 821.10, 823.00, 823.80, 823.90, 825.0, 835.00, 851.00, 852.20, 852.40, 854.00, 854.01, 854.02, 854.03, 854.06, 854.09, 860.0, 860.2, 861.20, 861.21, 862.0, 863.59, 863.80, 863.89, 863.90, 864.00, 864.05, 865.00, 865.04, 866.00, 867.0, 867.1, 870.9, 871.9, 873.70, 901.0, 902.20, 946.0, 952.00, 952.05, 952.10, 952.15, 952.2, 959.11 \newline \textbf{ICD-10:} G82.21, G82.22, G82.50, G93.5, G93.6, I73.9, J98.2, K55.0, L03.90, L08.9, L10.9, L27.0, L30.9, R40.1, R40.20, R56.1, R57.8, S01.50, S02, S02.1, S05, S06.0, S06.4, S06.5, S06.9, S10.8, S12, S14.1, S22.00, S22.2, S22.4, S24.1, S25.0, S27.30, S27.80, S32.00, S32.1, S32.40, S32.59, S32.60, S34.1, S35.29, S36.0, S36.11, S36.50, S36.9, S37.2, S42.10, S73.00 \\ \hline
\end{tabular}
\end{center}

\begin{table}[!htbp]
\caption{Sampling parameters used for posterior inference with the hybrid approach.}
\label{tab:table_sampling}
\centering
\footnotesize
\renewcommand{\arraystretch}{1.0}
\begin{tabular}{@{}p{5.5cm}p{10cm}@{}}
    \toprule
    \textbf{Parameter} & \textbf{Value} \\
    \midrule
    Sampling algorithm & No-U-turn sampler \\
    Chains & 4 \\
    Tuning steps per chain & 1,000 \\
    Draws per chain & 1,000 (4,000 per iteration) \\
    Target acceptance probability & 0.9 \\
    Maximum split-$\hat{R}$ & $<$ 1.01, all inferred parameters \\
    Minimum ESS & $\geq$ 100, all inferred parameters \\
    Maximum iterations & Not limited \\
    Runtime limit per iteration & 600 s \\
    Runtime limit per update & 3,600 s \\
    Initial prior & Uniform over parameter bounds \\
    Prior for repeated iteration & Posterior of the previous iteration (Gaussian copula, Gaussian kernel density estimate) \\
    Profile size & 1,000 samples \\
    Training window & 60 min, at least 12 measurements per vital sign \\
    Update interval & 5 min (at each new measurement) \\
    Random seed & Not fixed \\
    \bottomrule
\end{tabular}
\end{table}

\begin{table*}[!htbp]
\caption{Performance of a simple persistence baseline for forecasting tachycardia and
hypotension over 1, 3, 6, and 12 hours. The persistence baseline
assumes that the most recently observed value in a given excerpt persists throughout the forecast period. Metrics reported are true positive rate or sensitivity (TPR), false positive rate (FPR), true negative rate or specificity (TNR), false negative rate (FNR), and Prevalence as the proportion
of evaluated observations in which the condition was present.}
\label{tab:persistence}
\centering
\footnotesize
\sisetup{table-format=2.3, mode=text}
\renewcommand{\arraystretch}{1.0}
\begin{tabular}{@{}ll*{4}{S}@{\hspace{1.6em}}*{4}{S}@{}}
    \toprule
    & & \multicolumn{4}{c}{\textbf{Tachycardia}}
      & \multicolumn{4}{c@{}}{\textbf{Hypotension}} \\
    & & \multicolumn{4}{c}{(HR $>$ 100 bpm)}
      & \multicolumn{4}{c@{}}{(MAP $<$ 65 mmHg)} \\
    \cmidrule(lr){3-6} \cmidrule(l){7-10}
    \textbf{Metric} & \textbf{Group} & {$\leq$1\,h} & {$\leq$3\,h} & {$\leq$6\,h} & {$\leq$12\,h} & {$\leq$1\,h} & {$\leq$3\,h} & {$\leq$6\,h} & {$\leq$12\,h} \\
    \midrule
    \multirow{2}{*}{TPR (sensitivity)} & Vasopressor & 0.909 & 0.868 & 0.835 & 0.812 & 0.696 & 0.610 & 0.564 & 0.541 \\
     & No Vasopressor & 0.899 & 0.856 & 0.822 & 0.798 & 0.712 & 0.633 & 0.591 & 0.564 \\
    \addlinespace
    \multirow{2}{*}{FPR} & Vasopressor & 0.047 & 0.069 & 0.087 & 0.102 & 0.081 & 0.105 & 0.119 & 0.127 \\
     & No Vasopressor & 0.041 & 0.059 & 0.074 & 0.086 & 0.075 & 0.096 & 0.107 & 0.114 \\
    \addlinespace
    \multirow{2}{*}{TNR (specificity)} & Vasopressor & 0.953 & 0.931 & 0.913 & 0.898 & 0.919 & 0.895 & 0.881 & 0.873 \\
     & No Vasopressor & 0.959 & 0.941 & 0.926 & 0.914 & 0.925 & 0.904 & 0.893 & 0.886 \\
    \addlinespace
    \multirow{2}{*}{FNR} & Vasopressor & 0.091 & 0.132 & 0.165 & 0.188 & 0.304 & 0.390 & 0.436 & 0.459 \\
     & No Vasopressor & 0.101 & 0.144 & 0.178 & 0.202 & 0.288 & 0.367 & 0.409 & 0.436 \\
    \addlinespace
    \multirow{2}{*}{Prevalence} & Vasopressor & 0.330 & 0.329 & 0.328 & 0.327 & 0.210 & 0.208 & 0.208 & 0.207 \\
     & No Vasopressor & 0.282 & 0.281 & 0.281 & 0.280 & 0.206 & 0.205 & 0.206 & 0.206 \\

    \bottomrule
\end{tabular}
\end{table*}

\end{document}